\documentclass[%
 reprint,
 amsmath,amssymb,
 aps,
]{revtex4-2}

\usepackage{dcolumn}
\usepackage{bm}

\usepackage{graphicx,epsfig,subcaption,dsfont,amssymb,amsthm,amsfonts,amsbsy,mathrsfs,amscd}  
\def\qed{\leavevmode\unskip\penalty9999 \hbox{}\nobreak\hfill
	\quad\hbox{\leavevmode  \hbox to.77778em{%
			\hfil\vrule   \vbox to.675em%
			{\hrule width.6em\vfil\hrule}\vrule\hfil}}
	\par\vskip3pt}
\usepackage{tikz}  
\usepackage{pgf}   
\usepackage{multirow}
\usepackage[colorlinks,linkcolor=blue,anchorcolor=blue,citecolor=blue]{hyperref}
\usepackage{xcolor} 

\newtheorem{theorem}{Theorem}
\newtheorem{lemma}[theorem]{Lemma}
\newtheorem{definition}[theorem]{Definition}
\newtheorem{corollary}[theorem]{Corollary}

\newtheorem{example}[theorem]{Example}

\usepackage{amsmath}
\usepackage{enumerate}
\usepackage{algorithm}
\usepackage{algorithmic}
\usepackage{array}
\usepackage{lmodern}
\usepackage[normalem]{ulem}
\usepackage{ragged2e}
\usepackage{makecell}
\usepackage{booktabs}
\usepackage[T1]{fontenc}

\newcounter{appendixsection}

\newcommand{\ket}[1]{|#1\rangle}

\newcommand{\nc}{\newcommand}

\nc{\cA}{{\cal A}} \nc{\cB}{{\cal B}} \nc{\cC}{{\cal C}}
\nc{\cD}{{\cal D}} \nc{\cE}{{\cal E}} \nc{\cF}{{\cal F}}
\nc{\cG}{{\cal G}} \nc{\cH}{{\cal H}} \nc{\cI}{{\cal I}}
\nc{\cJ}{{\cal J}} \nc{\cK}{{\cal K}} \nc{\cL}{{\cal L}}
\nc{\cM}{{\cal M}} \nc{\cN}{{\cal N}} \nc{\cO}{{\cal O}}
\nc{\cP}{{\cal P}} \nc{\cQ}{{\cal Q}} \nc{\cR}{{\cal R}}
\nc{\cS}{{\cal S}} \nc{\cT}{{\cal T}} \nc{\cU}{{\cal U}}
\nc{\cV}{{\cal V}} \nc{\cW}{{\cal W}} \nc{\cX}{{\cal X}}
\nc{\cZ}{{\cal Z}}

 \nc{\bbA}{\mathbb{A}} \nc{\bbB}{\mathbb{B}} \nc{\bbC}{\mathbb{C}}
 \nc{\bbD}{\mathbb{D}} \nc{\bbE}{\mathbb{E}} \nc{\bbF}{\mathbb{F}}
 \nc{\bbG}{\mathbb{G}} \nc{\bbH}{\mathbb{H}} \nc{\bbI}{\mathbb{I}}
 \nc{\bbJ}{\mathbb{J}} \nc{\bbK}{\mathbb{K}} \nc{\bbL}{\mathbb{L}}
 \nc{\bbM}{\mathbb{M}} \nc{\bbN}{\mathbb{N}} \nc{\bbO}{\mathbb{O}}
 \nc{\bbP}{\mathbb{P}} \nc{\bbQ}{\mathbb{Q}} \nc{\bbR}{\mathbb{R}}
 \nc{\bbS}{\mathbb{S}} \nc{\bbT}{\mathbb{T}} \nc{\bbU}{\mathbb{U}}
 \nc{\bbV}{\mathbb{V}} \nc{\bbW}{\mathbb{W}} \nc{\bbX}{\mathbb{X}}
 \nc{\bbZ}{\mathbb{Z}}

\begin{document}

\preprint{APS/123-QED}

\title{Characterization of equal-entanglement subspaces}

\author{Jingyan Liu}
\affiliation{School of Science, Beijing Information Science and Technology University, Beijing, 102206, P. R. China}

\author{Ming-Jing Zhao}\email[]{zhaomingjingde@126.com (corresponding author)}
\affiliation{School of Science, Beijing Information Science and Technology University, Beijing, 102206, P. R. China}

\author{Lin Chen}\email[]{linchen@buaa.edu.cn  (corresponding author)}
\affiliation{School of Mathematics and Systems Science, Beihang University, Beijing, 100191, China}

\author{Yue Sun}
\affiliation{School of Mathematics, Nanjing University of Aeronautics and Astronautics, Nanjing, 210016, P. R. China}

\date{\today}

\begin{abstract}
The characterization of entanglement is a central problem in quantum information theory.
We propose the concept named the equal-entanglement (EE) subspaces, in which all pure states possess the same amount of entanglement. We first identify as two special cases the completely separable subspace consisting of all separable pure states of the $n$-partite system and the maximally entangled subspace consisting of all maximally entangled pure states of the bipartite system. Then we identify all EE subspaces of $\mathbb{C}^2\otimes\mathbb{C}^n$ and $\mathbb{C}^3\otimes\mathbb{C}^3$ generally. 
The tensor product structure of EE subspaces is also analyzed.
The tripartite structure has been explored by the EE spaces. The additivity of entanglement of formation for mixed states supported on the EE subspaces is discussed. As a byproduct, the entanglement of cost of some families of mixed state is presented. The results are also extended to the block coherence theory.
The prominent feature of the EE subspace is that the entanglement of the mixed states supported on the EE subspaces is constant for entanglement measures in terms of convex roof construction. Moreover, the entanglement of these mixed states cannot be increased assisted
by another party's local operations and classical communications. 

\vspace{1.0em} 
\end{abstract}

\maketitle


\section{Introduction}

Quantum entanglement, as a fundamental nonclassical resource in quantum information, plays a central role in quantum computing \cite{bennett93}, quantum communication\cite{jozsa03}, and quantum error correction \cite{gottesman97}. 
For decades, entanglement has remained central to fundamental inquiries into the interpretation of quantum theory. 
Its intrinsic properties are rich and subtle, and a host of open problems remain unresolved. 
Notably, the evaluation of the amount of entanglement generally poses considerable challenges.
To date, closed-form analytical expressions for the entanglement of formation (EOF) \cite{Hay01} are only known for arbitrary two-qubit mixed states and for certain classes of states possessing special symmetries or structures, including isotropic states, some $16\times16$ mixed states and maximally mixed state in the invariant sector \cite{Wil98,terhal00,fei03,moharramipour24}. 
As the regularized version of EOF, the entanglement of cost (EC) quantifies the minimum entanglement resource required to prepare a given entangled state by means of local operations and classical communication (LOCC) \cite{bennett96,vidal01}.
It admits exact analytical computation for arbitrary bipartite pure states, some low-rank mixed states, some high-dimensional completely antisymmetric states, two-qubit Bell-diagonal states,  Flower states, all two-mode Gaussian states, and any two-qubit states \cite{Hay01,Wil98,Vid02,yura03,matsumoto04,fang26,sen26,adesso26,dong26}. 
Since the EC provides a benchmark for the resource cost of quantum communication protocols \cite{devetak08} and distributed quantum computing \cite{eisert00}, its calculation has become a key research focus from both theoretical and practical perspectives. 

At a more fundamental level, the intrinsic characteristics of entangled states warrant further exploration.
In recent years, the distinctive properties of equal entangled states have attracted increasing attention.
The constraint of equal entanglement gives rise to nontrival connections with the distinguishability of quantum-state ensembles \cite{saha25}. The exact cloning for certain set of two nonmaximal but equally entangled states of two-qubit system had been calculated \cite{choudhary07}. In addition, equal entangled states appear in elegant joint measurement \cite{gisin19}. 
And equally entangled bases have been constructed from specific families of entangled phase states \cite{mansour17}.
Moreover, random distillation algorithms have been used to search for equally entangled two-qubit pure states \cite{deng18}.
The elegant joint measurement (EJM) is also composed of a set of bases with the same degree of entanglement \cite{gisin19,baumer21,huang22}. 

The equal-entanglement (EE) subspaces, which are consisted by equally entangled pure states, have been previously touched on in order to calculate the EOF \cite{Vid02}. 
Here, we formally propose this concept and investigate it systematically to  reveal the intrinsic feature of entanglement.
According to the definition of EE subspace, we know that for any mixed state \(\rho=\sum_{j}p_j|\psi_j\rangle\langle\psi_j|\) supported on the EE subspace, its average entanglement is a constant, that is, 
\begin{equation}\label{eq 1}
\sum_{j}p_j E(|\psi_j\rangle)={\rm Constant}
 \end{equation}
for given entanglement monotone $E$.
This fact induces two follow-ups. First, the entanglement of mixed state $\rho$ supported on the EE subspace is constant for any entanglement measures in form of convex roof construction, $E(\rho)=\min_{\{p_j,|\psi_j\rangle\}}\sum_{j}p_j E(|\psi_j\rangle),$
where the minimum is over all ensembles \(\{p_j,|\psi_j\rangle\}\) such that \(\rho=\sum_{j}p_j|\psi_j\rangle\langle\psi_j|\).
For example, the EOF is just one of this class of entanglement measures.
Furthermore, if its EOF is additive, then its EC is also a constant.
Second, Eq. (\ref{eq 1}) is equivalent to the relation
\begin{equation}
\label{eq 2}
\min_{\{p_j,|\psi_j\rangle\}}\sum_{j}p_j E(|\psi_j\rangle)=\max_{\{p_j,|\psi_j\rangle\}}\sum_{j}p_j E(|\psi_j\rangle),
 \end{equation}
where the minimum and maximum are over all ensembles \(\{p_j,|\psi_j\rangle\}\) such that \(\rho=\sum_{j}p_j|\psi_j\rangle\langle\psi_j|\).
Obviously, the left hand side (LHS) is no more than the right hand side (RHS). But whether the LHS is strictly less than the RHS is still open \cite{MJ}. Here, the EE subspace answers this question from a different perspective and the construction of EE subspaces provides large families for the relation in Eq. (\ref{eq 2}).
Operationally, Eq. (\ref{eq 2}) implies that there does not exist extra entanglement in mixed state 
$\rho$ that can be extracted with the help of another party's LOCC. Therefore, there does not exist hidden entanglement that can be unlocked with the help of another party's LOCC \cite{cohen98,divincenzo99,smolin05}.

The rest of this paper is organized as follows. In Sec. \ref{sec pre}, we introduce the necessary preliminaries. In Sec. \ref{sec basic}, we introduce some concepts about subspaces and characterize the completely separable subspaces of the $n$-partite system and maximally entangled subspaces of the bipartite system. In Secs. \ref{sec ee2n} and \ref{sec ee33}, we identify all EE spaces of $\mathbb{C}^2\otimes\mathbb{C}^n$ and $\mathbb{C}^3\otimes\mathbb{C}^3$ respectively. In Sec. \ref{sec app}, we present several applications of EE subspaces. In Sec. \ref{sec tenproEE}, we first address the more general question of whether arbitrary tensor products of EE spaces remain EE spaces and derive a necessary and sufficient condition for tensor products of EE subspaces to be EE spaces. In Sec. \ref{subsec tri}, we use an EE subspace to construct a tripartite pure state whose marginal states are all supported on EE subspaces. In Sec. \ref{subsec EE EB}, we investigate the relationship between EE and entanglement-breaking (EB) spaces and resolved the computation of the EOF and EC for some mixed states. Finally, in Sec. \ref{subsec ebc}, we employ EE subspaces to construct spaces consisting of states with equal-block coherence.

\section{Preliminaries}
\label{sec pre}

Let $\mathcal{H}_n=\mathbb{C}^{d_1} \otimes \mathbb{C}^{d_2} \otimes \cdots \otimes \mathbb{C}^{d_n}$ denote the $n$-partite Hilbert space consisting of $n$ subspaces, and the $j$-th subspace is described by $\mathbb{C}^{d_j}$ for $j=1,2,\cdots ,n$. 
In the Hilbert space $\mathbb{C}^{d_1}\otimes \mathbb{C}^{d_2}$ with orthonormal bases $\{|u_i\rangle\}$ in $\mathbb{C}^{d_1}$ and $\{|v_j\rangle\}$ in $\mathbb{C}^{d_2}$, any pure state
$ |\psi\rangle=\sum_{i=0}^{d_1-1}\sum_{j=0}^{d_2-1}\psi_{ij}|u_i\rangle|v_j\rangle$ with $\sum_{i=0}^{d_1-1}\sum_{j=0}^{d_2-1}\left|\psi_{ij}\right|^2=1$
is in one-to-one correspondence with a $d_1 \times d_2$ complex matrix $M=(\psi_{ij})$ consisting of the coefficients of $ |\psi\rangle$. 
The reduced density matrix on the subspace $\mathbb{C}^{d_1}$ is readily given by $\rho_A=\mathrm{Tr}_{B}(|\psi\rangle\langle\psi|)=MM^{\dagger}$. The state $|\psi\rangle$ can also be expressed in Schmidt decomposition form. Let \(\boldsymbol{\lambda}_{\psi}=(\lambda_1,\dots,\lambda_{d_1})\) denote the vector of eigenvalues of the reduced density matrix on subsystem $A$ of $|\psi\rangle$, arranged in descending order. Then $(\sqrt{\lambda_1},\dots,\sqrt{\lambda_{d_1}})$ is called the Schmidt vectors of $|\psi\rangle$. 
In this work, we consider the  entanglement monotone as the {\it strict} concave function of the Schmidt vectors. 

\begin{lemma}  \label{le eiff}  
    For any two pure states $|\psi_1\rangle$, $|\psi_2\rangle$ in the space $\mathbb{C}^2\otimes \mathbb{C}^n$, and any entanglement monotone $E$, 
    \begin{equation}
        E(|\psi_1\rangle)=E(|\psi_2\rangle) \iff \boldsymbol{\lambda}_{\psi_1}=\boldsymbol{\lambda}_{\psi_2}. 
    \end{equation}
    \begin{proof}
        The sufficiency is evident. For the necessity, since any state in $\mathbb{C}^2\otimes \mathbb{C}^n$ has only two Schmidt coefficients $\sqrt{\lambda},\ \sqrt{1-\lambda}$ with $\lambda\in[0,1]$, so any entanglement monotone $E$  is a concave function of the  single parameter $\lambda$ \cite{vidal00}.  According to the majorization relation \cite{nielsen99},  the necessity is done. 
    \end{proof}
\end{lemma}

In \(\mathcal K_1,\mathcal K_2\subseteq \mathbb{C}^{d_1} \otimes \mathbb{C}^{d_2} \) $(d_1\leq d_2)$, suppose $\mathcal{K}$ is a subspace with dimension $r$,
say $\mathcal{K}={\rm span} \{ |\eta_1\rangle, |\eta_2\rangle, \cdots, |\eta_r\rangle\} $, with 
\begin{equation}\label{eq ki}
    |\eta_i\rangle=\sum_{j=0}^{d_2-1} K_j |i\rangle |j\rangle,
\end{equation}
with $i=1,2,\cdots, r$ and matrix $K_j$. Then the subspace  $\mathcal{K}$ is one-to-one corresponding to an isometry 
\begin{equation}  \label{eq isomap}
    V_{\mathcal{K}}: \mathbb{C}^r \rightarrow \mathcal{K}
\end{equation}
with $V_{\mathcal{K}}|i\rangle=|\eta_i\rangle$. By the Stinespring theorem \cite{king05}, the isometry $V_{\mathcal{K}}$ is one-to-one corresponding to a quantum channel 
\begin{equation}   \label{eq chan}
    \Phi_{\mathcal{K}}(\rho)=\mathrm{Tr}_B(V_{\mathcal{K}}\rho V_{\mathcal{K}}^{\dagger}), 
\end{equation}
which acts on $\mathbb{C}^r$ with  Kraus operators $\{K_j\}_j $ determined by the pure states in  $\mathcal{K}$ as in Eq. (\ref{eq ki}) satisfying $\sum_{j=0}^{d_2-1} K_j^\dagger K_j =I$. 
Therefore, we have 
$$
\mathcal{K} \longleftrightarrow V_{\mathcal{K}}   \longleftrightarrow \Phi_{\mathcal{K}}.
$$

Furthermore, we denote the set of quantum states supported on the Hilbert space $\mathcal{K}$ as ${\cal D} (\mathcal{K})$.
Two bipartite subspaces \(\mathcal K_1,\mathcal K_2\subseteq \mathbb{C}^{d_1} \otimes \mathbb{C}^{d_2} \) of equal dimension are said to be local unitary (LU) equivalent if there exist local unitary operators \(U_A \) acting on $ \mathbb{C}^{d_1}$ and \(U_B\)  acting on $\mathbb{C}^{d_2} $ such that $U_A\otimes U_B|\psi\rangle\in \mathcal K_2$
for all \(|\psi\rangle\in \mathcal K_1\). We denote this equivalence by \(\sim_{\mathrm{LU}}\). 


\section{The basic concepts of subspaces}\label{sec basic}

We shall recall from Ref. \cite{KPP04} the definition of completely entangled subspaces in Definition \ref{def ces} and a relevant result in Lemma \ref{le ces}. Then we introduce the definition for completely separable subspaces in Definition \ref{def css}.

\begin{definition} {\cite{KPP04}}  \label{def ces}  
A nonzero subspace $\mathcal{G} \subset  \mathcal{H}_n$ is said to be completely entangled if $\mathcal{G}$ contains no nonzero product vector of the form $|u_1\rangle \otimes |u_2\rangle \otimes \cdots \otimes |u_n\rangle$ with $|u_j\rangle \in \mathbb{C}^{d_j}$ for $j=1,2,\cdots,n$. 
\end{definition}

\begin{lemma} {\cite{KPP04}} \label{le ces}
    Let $\mathcal{E}$ be the collection of all completely entangled subspaces of
    $\mathbb{C}^{d_1} \otimes \mathbb{C}^{d_2} \otimes \cdots \otimes \mathbb{C}^{d_n}$. Then
    \begin{equation*}
        \max_ {\mathcal{G}\in\mathcal{E}} \dim \mathcal{G} = d_1d_2\dots d_n - \left(d_1 + d_2 + \dots + d_n\right) + n - 1. 
    \end{equation*}
\end{lemma}

\begin{definition}   \label{def css}
    A nonzero subspace $\mathcal{S} \subseteq \mathcal{H}_n$ is said to be completely separable if every state in it is in product form $|u_1\rangle\otimes\cdots\otimes |u_n\rangle$ with $|u_j\rangle \in \mathbb{C}^{d_j}$ for $j=1,2,\cdots,n$.
\end{definition}

All completely separable subspaces of an arbitrary multipartite system admit a clear characterization, as stated in Theorem \ref{le sep} and the proof is presented in Appendix \ref{app:col nsep}.

\begin{theorem}   \label{le sep}
    Let $\mathcal{H}_n = \mathbb{C}^{d_1} \otimes \mathbb{C}^{d_2} \otimes \cdots \otimes \mathbb{C}^{d_n}$, and let $\mathcal{S} \subseteq \mathcal{H}_n$ be a completely separable subspace. Then 
    \begin{equation}   \label{eq multisep}
        \mathcal{S} \subseteq |w_1\rangle \otimes \cdots \otimes |w_{k-1}\rangle \otimes \mathbb{C}^{d_k} \otimes |w_{k+1}\rangle \otimes \cdots \otimes |w_n\rangle
    \end{equation} 
    with some pure states $|w_i\rangle \in \mathbb{C}^{d_i}$, for $i=1,\cdots, k-1,k+1,\cdots ,n$, and $k=1,2,\cdots ,n$. 
\end{theorem}

 \begin{definition}   \label{def subsp}
A nonzero subspace $\mathcal{X}_{m}^{d_1,d_2} \subseteq \mathbb{C}^{d_1} \otimes \mathbb{C}^{d_2}$ is said to be an equal-entanglement (EE) subspace if every state of this subspace has the same degree of entanglement, with $m=\dim \mathcal{X}_{m}^{d_1,d_2} $ and $m\leq d_1d_2$. We denote  $E(\mathcal{X}_{m}^{d_1,d_2} )$ as the entanglement of subspace, which is entanglement of any pure state in $\mathcal{X}_{m}^{d_1,d_2}$.
\end{definition}

We call \(\mathcal{G}\subseteq \mathbb{C}^{d_1}\otimes \mathbb{C}^{d_2}\) a maximally entangled subspace if every state in \(\mathcal{G}\) is maximally entangled. The maximally entangled subspaces of the space $\mathbb{C}^{d_1} \otimes \mathbb{C}^{d_2} (\ d_1\leq d_2$), a special kind of EE space, can also be clearly characterized, as stated in Theorem \ref{th emesmn} and the proof is shown in Appendix \ref{app:th emesmn}.

\begin{theorem}  \label{th emesmn}
Suppose $d_1\leq d_2$, $d_2=d_1q+r$ with $ 0\le r<d_1$ and $q$ some positive integer.
All maximally entangled subspaces of the space $\mathbb{C}^{d_1}\otimes \mathbb{C}^{d_2}$ are contained in the EE subspace 
    \begin{equation}   \label{eq mesmn}
        \mathcal{G}_{q}^{d_1,d_2}  \sim_{\mathrm{LU}}  \mathrm{span} \left\{ |\gamma_{1}\rangle,\ |\gamma_{2}\rangle,\ \cdots,\ |\gamma_{q}\rangle \right\}
    \end{equation}
    with $|\gamma_{k}\rangle=\frac{1}{\sqrt{d_1}}\sum_{i=0}^{d_1-1}|i,i+(k-1)d_1\rangle$, for $k=1,2,\cdots, q$. 
\end{theorem}



\section{Equal-entanglement subspaces in $\mathbb{C}^2 \otimes \mathbb{C}^n$}
\label{sec ee2n}

In this section, we characterize, up to LU equivalence, all EE subspaces of \(\mathbb{C}^2\otimes\mathbb{C}^n\). Disregarding a global phase, a one-dimensional EE subspace of any space corresponds to a unique quantum state. As this case is trivial, it is not considered further. If a second subscript appears in the subspace notation \(\mathcal{G}_{m}^{d_1,d_2}\) or \(\mathcal{S}_{m}^{d_1,d_2}\), it serves to enumerate the subspaces. For example, \(\mathcal{G}_{m_1,m_2}^{d_1,d_2}\) denotes the \(m_2\)-th subspace.

Now we aim to characterize all two-dimensional entangled EE subspaces in $\mathbb{C}^2 \otimes \mathbb{C}^n$,
since all completely separable subspaces have already been completely characterized by Theorem \ref{le sep}.
For convenience, we choose the von Neumann entanglement entropy as the entanglement monotone. 
For a bipartite pure state $|\psi\rangle\in\mathbb{C}^{d_1} \otimes \mathbb{C}^{d_2}$, its von Neumann entanglement $E_{f}$ is defined as \cite{sp97} 
\begin{equation}  \label{eq schm}
E_{f}(|\psi\rangle)
=H(\boldsymbol{\lambda}_{\psi}),
\end{equation}
with $H(\boldsymbol{\lambda}_{\psi})=-\sum_i \lambda_i \log_2 \lambda_i$ the Shannon entropy.

\begin{theorem}  \label{la 2cces}
In the space $\mathbb{C}^2 \otimes \mathbb{C}^n$, the two-dimensional entangled EE subspaces are given as follows: 
\begin{enumerate}[(i)]
       \item When $n=2$, no such subspaces exists; 
       
       \item When $n=3$, the subspace is unique, namely 
       \begin{equation}    \label{eq th84}
        \mathcal{G}^{2,3}_{2} \sim_{\mathrm{LU}} \mathrm{span} \left\{ \sqrt{\frac{2}{3}}|00\rangle + \sqrt{\frac{1}{3}}|11\rangle,\ \sqrt{\frac{1}{3}}|01\rangle+\sqrt{\frac{2}{3}}|12\rangle  \right\}
        \end{equation}
        with entanglement $E_{f}\left( \mathcal{G}^{2,3}_{2} \right)=H\left(\frac{2}{3},\frac{1}{3}\right)$;
        \item When $n=4$, the subspaces are 
        \begin{equation}   \label{eq th96}
        \begin{split}
            \mathcal{G}^{2,4}_{2,1}(\theta) \sim_{\mathrm{LU}}  \mathrm{span} \{ &\cos \theta |00\rangle+ \sin \theta |11\rangle,\ \\ &\cos \theta |02\rangle+ \sin \theta |13\rangle \}
        \end{split}
    \end{equation}
    with $0<\theta \leq \frac{\pi}{4}$,  and entanglement $E_{f}\left( \mathcal{G}^{2,4}_{2,1}(\theta) \right)=H(\cos^2 \theta, \sin^2 \theta)$;
  \begin{equation}   \label{eq th97}
        \begin{split}
            &\mathcal{G}^{2,4}_{2,2}(\nu) \sim_{\mathrm{LU}} \mathrm{span} \Bigg\{ \sqrt{\nu} |00\rangle+ \sqrt{1-\nu} |11\rangle,\ \\
            & \sqrt{1-\nu}|02\rangle+\frac{|2\nu-1|}{\sqrt{\nu}} |10\rangle+ \sqrt{\frac{(1-3\nu)(\nu-1)}{\nu}} |13\rangle \Bigg\} 
        \end{split}
\end{equation}
    with $\frac{1}{3} \leq \nu <1$, and entanglement $E_{f}\left(\mathcal{G}^{2,4}_{2,2}(\nu) \right)=H(\nu, 1-\nu)$;
     \item When $n\geq 5$, there are no more EE subspaces.
\end{enumerate}
\end{theorem}

The first item can be directly obtained by Lemma \ref{le ces}.
We leave the proof of the other two items in Appendix \ref{app:A}. Specifically, for $\nu=\frac{1}{3}$, subspaces $\mathcal{G}^{2,4}_{2,2}$ is LU equivalent to $\mathcal{G}^{2,3}_{2}$. Moreover, for $\theta=\frac{\pi}{4},\ \nu=\frac{1}{2}$, $\mathcal{G}^{2,4}_{2,1}(\theta)=\mathcal{G}^{2,4}_{2,2}(\nu)$ is factually the two-dimensional maximally entangled subspace in Eq. (\ref{eq mesmn}).

Next we come to characterize all $m$-dimensional entangled EE subspaces with $m\geq3$. 

\begin{theorem}    \label{le necns}
    In $\mathbb{C}^2 \otimes \mathbb{C}^n (n\geq6)$, the $m$-dimensional entangled  EE subspaces are given by 
    \begin{equation}  \label{eq neces}
\begin{split}
        \mathcal{G}^{2,n}_{m}(\theta) \sim_{\mathrm{LU}} \mathrm{span}\{&\cos\theta\ket{0,2j}+\sin\theta\ket{1,2j+1}\}_{j=0}^{m-1} 
\end{split}
    \end{equation}
 with $\theta\in(0,\pi/4]$, the entanglement $E_{f}\left( \mathcal{G}^{2,n}_{m}(\theta) \right)=H\left(\cos^2 \theta, \sin^2 \theta\right)$, and $m=3,4,\cdots,[n/2]$.
\end{theorem}
We leave the proof in Appendix \ref{app:le necns}. Together, Theorems \ref{le sep}, \ref{la 2cces} - \ref{le necns} immediately yield all entangled EE subspaces of bipartite space $\mathbb{C}^2 \otimes \mathbb{C}^n$ for $n \in \mathbb{Z^+}$.  
The results are summarized in FIG. \ref{fig:subspace_tree}, which includes two two-dimensional completely separable subspaces in $\mathbb{C}^2 \otimes \mathbb{C}^2$: $\mathcal{S}^{2,2}_{2,1} \sim_{\mathrm{LU}} \mathrm{span} \left\{|00\rangle,\ |10\rangle \right\}$, $\mathcal{S}^{2,2}_{2,2} \sim_{\mathrm{LU}} \mathrm{span} \left\{ |00\rangle,\ |01\rangle  \right\}$; three-dimensional completely separable subspaces in $\mathbb{C}^2 \otimes \mathbb{C}^3$: $\mathcal{S}^{2,3}_{3} \sim_{\mathrm{LU}} \mathrm{span} \left\{ |00\rangle,\ |01\rangle ,\ |02\rangle \right\}$, and $n$-dimensional completely separable subspaces in $\mathbb{C}^2 \otimes \mathbb{C}^n$ generally: $\mathcal{S}^{2,n}_{n} \sim_{\mathrm{LU}} \mathrm{span} \left\{ |00\rangle,\ |01\rangle ,\ \cdots,\ |0,n-1\rangle \right\}$ with $n\geq 3$.

\begin{figure*}[htb]
\centering
\[
\substack{\mathbb{C}^2 \otimes \mathbb{C}^n\\ (n\ge 6)}\text{ }
\left\{
\begin{array}{@{}l@{}}
\mathcal{S}^{2,n}_{n} \\[6pt]
\mathcal{G}\subseteq\mathcal{G}^{2,n}_{m}\ \text{in Eq.}\  \eqref{eq neces} \\[8pt]
\cdots
\mathbb{C}^2 \otimes \mathbb{C}^6\text{ }
\left\{
\begin{array}{@{}l@{}}
\mathcal{S}^{2,6}_{6}  \\[6pt]
\mathcal{G}^{2,6}_{3}(\theta)\ \text{in Eq.}\  \eqref{eq neces} \\[8pt]
\mathbb{C}^2 \otimes \mathbb{C}^5\text{ }
\left\{
\begin{array}{@{}l@{}}
\mathcal{S}^{2,5}_{5}  \\[6pt]
\mathbb{C}^2\otimes \mathbb{C}^4\text{ }
\left\{
\begin{array}{@{}l@{}}
\mathcal{S}^{2,4}_{4}\\
\mathcal{G}^{2,4}_{2,1}(\theta)\ \text{in Eq.} \  \eqref{eq th96} \\
\mathcal{G}^{2,4}_{2,2}(\nu)\ \text{in Eq.} \  \eqref{eq th97}\\[6pt]
\mathbb{C}^2\otimes \mathbb{C}^3\text{ }
\left\{
\begin{array}{@{}l@{}}
\mathcal{S}^{2,3}_{3} \\   
\mathcal{G}^{2,3}_{2}\ \text{in Eq.} \  \eqref{eq th84}\\
\mathbb{C}^2\otimes \mathbb{C}^2\text{ }
\left\{
\begin{array}{@{}l@{}}
\mathcal{S}_{2,1}^{2,2}\\
\mathcal{S}_{2,2}^{2,2}\\
\end{array}
\right.
\end{array}
\right.
\end{array}
\right.
\end{array}
\right.
\end{array}
\right.
\end{array}
\right.
\]
\caption{All EE subspaces of $\mathbb{C}^2 \otimes \mathbb{C}^n\ $ with $n\geq 2$ and $3\leq m\leq [n/2]$. 
}
\label{fig:subspace_tree}
\end{figure*}

\section{Equal-entanglement subspace of two-qutrit system}
\label{sec ee33}

In this section, we construct all entangled EE subspaces in  $\mathbb{C}^3 \otimes \mathbb{C}^3$.

\begin{lemma}   \label{le 33rank2}
    Let $\cG \subseteq \mathbb{C}^3 \otimes \mathbb{C}^3$ be an entangled EE subspace with $\dim(\cG)\geq 2$. All states in $\cG$ have Schmidt rank two. 
\end{lemma}

We leave the proof in Appendix \ref{app:le 33rank2}. 
Based on Lemma \ref{le 33rank2}, we get the following result.

\begin{theorem}
  In  $\mathbb{C}^3 \otimes \mathbb{C}^3$,  the dimension of entangled EE subspace is at most three. 
\end{theorem}
\begin{proof}
We refer to the summarized fact in Ref. \cite{PGM97} with a result of Westwick \cite{RW87, RW90}. That is, the maximal dimension denoted by $\sigma_{\mathbb{C}}(m,n,k)$ of a complex linear space of $m \times n$ matrices whose nonzero elements all have rank $k$ satisfies 
   \begin{equation*}
       m-k+1\leq \sigma_{\mathbb{C}}(m,n,k)\leq m+n-2k+1,\ m\geq n\geq k \geq2. 
   \end{equation*}
   Based on this and Lemma \ref{le 33rank2}, the maximal dimension of the EE subspace of two-qutrit is at most three. 
\end{proof}

Hence it suffices to consider only the two and three-dimensional entangled EE subspaces of two-qutrit system. 

\begin{theorem}    \label{th 33eces23}
  In  $\mathbb{C}^3 \otimes \mathbb{C}^3$, the entangled EE subspaces are given by the following subspaces, 
\begin{enumerate}[(i)]
    \item two-dimensional entangled EE subspaces includes $ \mathcal{G}^{2,3}_{2}$ in Eq. \eqref{eq th84} and
     \begin{equation}   \label{eq 33eces21}
    \mathcal{G}^{3,2}_{2} \sim_{\mathrm{LU}} \mathrm{span} \left\{ \sqrt{\frac{2}{3}}|00\rangle+\sqrt{\frac{1}{3}}|11\rangle,\ \sqrt{\frac{1}{3}}|10\rangle+\sqrt{\frac{2}{3}}|21\rangle \right\},
    \end{equation}
   which is the exchange of two subsystems of $ \mathcal{G}^{2,3}_{2}$, with entanglement $E_{f}\left(  \mathcal{G}^{2,3}_{2,3} \right)= E_{f}\left( \mathcal{G}^{3,2}_{2}\right)=H\left(\frac{2}{3},\frac{1}{3}\right)$.
    And one more
    \begin{equation}   \label{eq 33eces22}
       \begin{split}
               \mathcal{G}^{3,3}_{2}(\theta) \sim_{\mathrm{LU}} \mathrm{span} \{ & \cos\theta|02\rangle+\sin\theta|20\rangle,\cos\theta|12\rangle+\sin\theta|21\rangle \}
       \end{split}
    \end{equation}
    with $\theta\in(0,\frac{\pi}{4}]$, and entanglement $E_{f}\left( \mathcal{G}^{3,3}_{2}(\theta)\right)=H\left(\cos^2 \theta, \sin^2 \theta\right)$; 
    \item three-dimensional EE subspace: 
    \begin{equation}   \label{eq 33eces3}
    \begin{split}
            \mathcal{G}^{3,3}_{3} \sim_{\mathrm{LU}} \mathrm{span} \Bigg\{& \frac{1}{\sqrt{2}}(|02\rangle-|20\rangle),\ \frac{1}{\sqrt{2}}(|12\rangle-|21\rangle),\\
            &\frac{1}{\sqrt{2}}(|01\rangle-|10\rangle) \Bigg\},
    \end{split}
    \end{equation}    
     with entanglement $E_{f}(\mathcal{G}^{3,3}_{3})=1$.
\end{enumerate}
\end{theorem}
We leave the proof in Appendix \ref{app:th 33eces23}. 
Eq. \eqref{eq 33eces3} is exactly the two-qutrit antisymmetric subspace.
Operationally, the antisymmetric subspace is important as a measurement space. It can be used to directly measure purity and the overlap between different quantum states. Furthermore, together with the symmetric projection, it constitutes an optimal programmable measurement of quantum states \cite{starek22}. In addition, the antisymmetric space can serve as a simulation space for Fermi statistics and an encoding space for quantum simulations \cite{sansoni12}.

\section{Discussions and applications}
\label{sec app}

In this section, we first extend the discussion about EE subspaces into multipartite systems.
More explicitly, we address the more general question of whether arbitrary tensor products of EE spaces remain EE spaces and derive a necessary and sufficient condition for tensor products of EE subspaces to be EE spaces in Sec. \ref{sec tenproEE}. Then we construct a tripartite pure state whose marginal states are all supported on EE subspaces
in Sec. \ref{subsec tri}. 
After that, we investigate the relationship between EE and entanglement-breaking (EB) spaces and resolved the computation of the EOF and EC for some mixed states in Sec. \ref{subsec EE EB}.
Finally, we employ EE subspaces to construct subspaces consisting of states with equal block coherence in Sec. \ref{subsec ebc}.

\subsection{Tensor product of EE subspaces}  
\label{sec tenproEE}

In this subsection, we investigate whether the tensor products of some EE subspaces are still EE subspaces.
We employ the correspondence between subspace and quantum channel. 
For any subspaces $\mathcal{K}_1 \subseteq \mathcal{H}_{A_1B_1}$ and $\mathcal{K}_2 \subseteq \mathcal{H}_{A_2B_2} $, suppose their corresponding quantum channels are $\Phi_1$ and $\Phi_2$, and  isometries are $V_1$ and $V_2$ respectively according to Sec. II. Then the quantum channel and isometry corresponds to $\mathcal{K}_1\otimes \mathcal{K}_2$ are $\Phi_1 \otimes \Phi_2$ and $V_1\otimes V_2$ respectively.

For any EE subspaces $\mathcal{K}_1 ={\rm span} \{|v_i^{(1)}\rangle\}_i  \subseteq \mathcal{H}_{A_1B_1}$ and  $\mathcal{K}_2 ={\rm span} \{|v_j^{(2)}\rangle\}_j \subseteq \mathcal{H}_{A_2B_2}$, for any pure state $|\Psi\rangle_{A_1B_1A_2B_2}=\sum_{i,j} \psi_{ij} |v_i^{(1)}\rangle_{A_1B_1} |v_j^{(2)}\rangle_{A_2B_2} \in \mathcal{K}_1\otimes\mathcal{K}_2$, suppose its
preimage is $|\psi\rangle=\sum_{i,j} \psi_{ij} |ij\rangle$ under the isometry $V_1\otimes V_2$. Then there exist unitary operators $U_1$ and $U_2$ such that $|\psi\rangle=U_1\otimes U_2 (\sum_i \sqrt{\lambda_i}|ii\rangle)$. If the quantum channels are unitary covariant, that is, 
$\Phi_i(U\rho U^{\dagger})=V\Phi_i(\rho)V^{\dagger}  $
for any quantum state $\rho$ and unitary operators $U$ and $V$ \cite{holevo93,nechita26},
then 
\begin{eqnarray*}
&&E_{f}(|\Psi\rangle_{A_1A_2:B_1B_2})\\
&=&S({\rm Tr_{B_1B_2}} |\Psi\rangle_{A_1A_2:B_1B_2}\langle \Psi|)\\
&=&S\left(\Phi_1\otimes \Phi_2\left(\sum_{ij} \sqrt{\lambda_{i}\lambda_{j}} |ii\rangle \langle jj|\right)\right).
\end{eqnarray*}
In this case, the subspace $ \mathcal{K}_1\otimes\mathcal{K}_2$ is an EE subspace under $A_1A_2:B_1B_2$ if and only if 
\begin{equation}  \label{eq eeequitenpro}
\begin{split}
D(\boldsymbol{\lambda}_{\psi}):=&E_{f}(|\Psi\rangle) -E_{f}(\mathcal{K}_1)-E_{f}(\mathcal{K}_2)
\end{split}
\end{equation}
is equal to zero for any $|\Psi\rangle \in \mathcal{K}_1\otimes\mathcal{K}_2$. 

\begin{figure}[ht]
    \centering
    \includegraphics[width=0.5\textwidth, height=0.2\textheight, keepaspectratio]{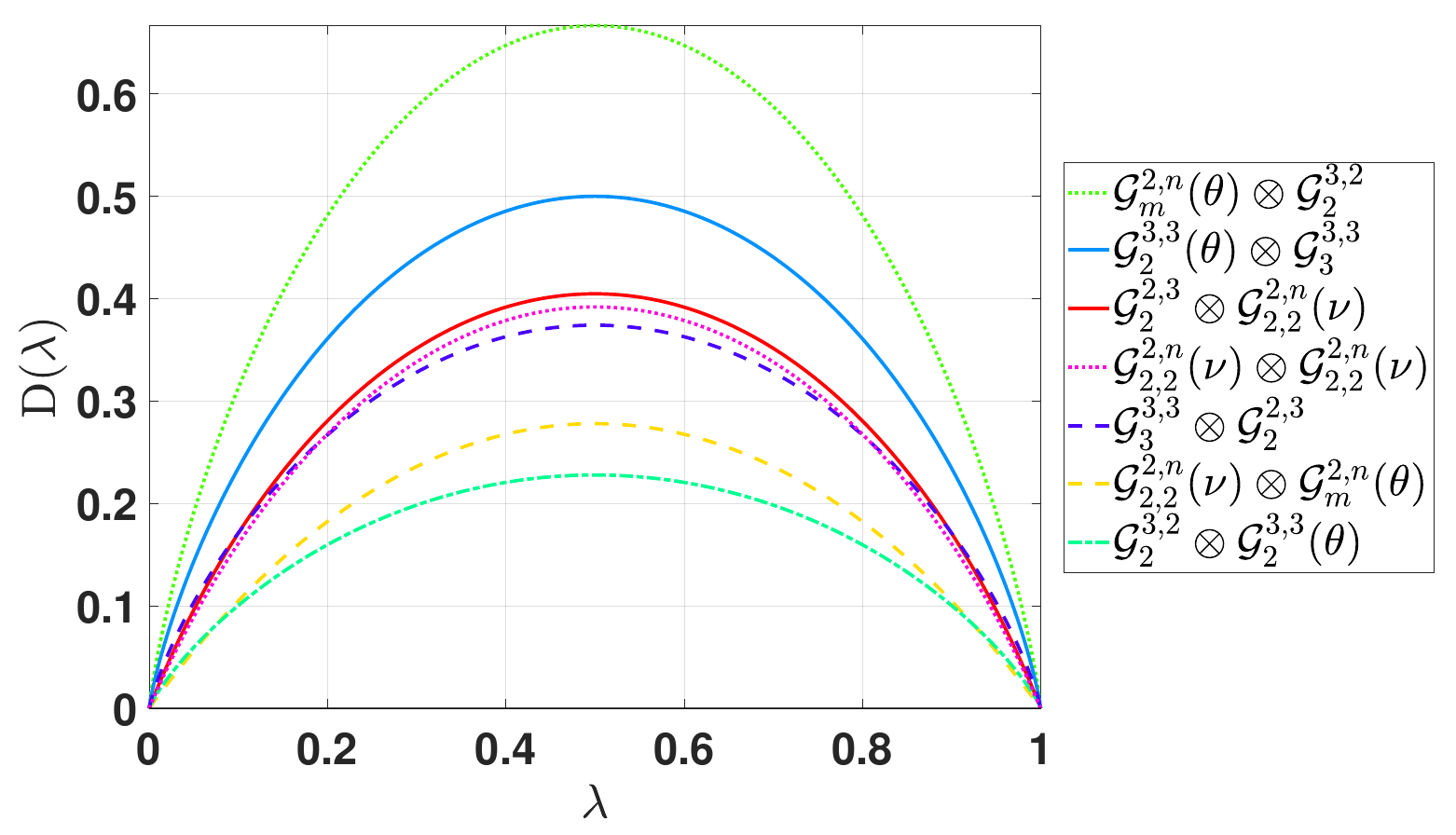}
    \caption{(Color Online) The difference in entanglement between arbitrary states in the tensor product and its constituent bipartite EE spaces. The vertical axis $D(\lambda)$ represents the function defined in Eq. \eqref{eq eeequitenpro}. For these seven pairs of tensor products $\mathcal{G}'\otimes\mathcal{G}''$ with $n\geq4$ and $m=2$, the parameters $\nu$ and $\theta$ in the first subspace $\mathcal{G}'$ are set to $\nu=0.36$ and $\theta=0.523599$, while those in the second subspace $\mathcal{G}''$ are set to $\nu=0.64$ and $\theta=0.523599$. }
    \label{fig:tensor product is EE}
\end{figure}

Now we consider the tensor product of  EE subspaces found in Secs. \ref{sec ee2n} and \ref{sec ee33} by the method above. 
The channels corresponding to these EE spaces are given in TABLE \ref{tab:EE_channel}. In this table, 
\begin{equation}   \label{eq J123}
\begin{split}
&J_1 = \frac{1}{\sqrt{2}}
\begin{pmatrix}
0 & 1 & 0 \\
1 & 0 & 1 \\
0 & 1 & 0
\end{pmatrix},\ 
J_2 = \frac{1}{\sqrt{2}}
\begin{pmatrix}
0 & -i & 0 \\
i & 0 & -i \\
0 & i & 0
\end{pmatrix},\\ 
&J_3 =
\begin{pmatrix}
1 & 0 & 0 \\
0 & 0 & 0 \\
0 & 0 & -1
\end{pmatrix}. 
\end{split}
\end{equation}
Channels $\Phi_1$ and $\Phi_6$ are all transpose depolarizing channels \cite{datta06}; channel $\Phi_2$ is a depolarizing channel \cite{king03}; channel $\Phi_3$ is an entanglement-breaking channel \cite{shor02}; channel $\Phi_4$ is an $SU(2)$-covariant channel \cite{fannes04}; channel $\Phi_5$ is a quantum erasure channel \cite{bennett97}. In addition, these channels are all unitarily covariant and one can verify them directly
except for channel $\Phi_4$, whose proof of unitary covariance is provided in Appendix \ref{app:ucPhi4}. 
By direct calculation of the difference in Eq. (\ref{eq eeequitenpro}) with respect to the channels $\{\Phi_i\}_{i=1}^6$, we find that the tensor product of any two EE spaces in Secs. \ref{sec ee2n} and \ref{sec ee33} is no longer an EE space, except for the subspaces in Eq.~\eqref{eq neces}.
Additionally, we select eight pairs of tensor products and plot their corresponding functions in Eq. \eqref{eq eeequitenpro} in FIG \ref{fig:tensor product is EE}. 

\begin{table}[htbp]
\centering
\small
\caption{The correspondence between the EE subspaces in Secs. \ref{sec ee2n} and \ref{sec ee33} and quantum channels with $n\geq4$ and $m\geq2$, and $\frac{1}{3}\leq \nu <1$, $0<\theta\leq\pi/4$. The superscript $\mathrm{T}$ denotes the transpose of the density matrix. Symbols $\sigma_i,\ i=x,y,z$ denote the Pauli matrices.
The expressions for $J_i,\ i=1,2,3$, are given in \eqref{eq J123}.}
\label{tab:EE_channel}

\renewcommand{\arraystretch}{1.4}
\setlength{\tabcolsep}{6pt}

\begin{tabular}{ll} 
\toprule 
\textbf{EE space} & \textbf{Channel} \\ 
\midrule 

$\mathcal{G}^{2,3}_{2}$ in Eq.~\eqref{eq th84} &
$\displaystyle
\Phi_1(\rho)
=
\frac{1}{3}\rho^{\mathrm{T}}
+
\frac{1}{3}I_2
$, 
\\
\midrule

$\mathcal{G}^{2,n}_{2,2}(\nu)$ in Eq.~\eqref{eq th97} &
$\displaystyle
\Phi_2(\rho)
=
\sqrt{\nu}\,\rho
+
\frac{1-\sqrt{\nu}}{2}I_2 
$
\\
\midrule 

$\mathcal{G}^{2,n}_{m}(\theta)$ in Eq.~\eqref{eq neces} &
$\displaystyle
\Phi_3(\rho)
=
\cos^2\theta\,|0\rangle\langle 0|
+
\sin^2\theta\,|1\rangle\langle 1|
$
\\
\midrule

$\mathcal{G}^{3,2}_{2}$ in Eq.~\eqref{eq 33eces21} &
$\displaystyle
\Phi_4(\rho)
=
\frac{1}{3}
\left[
I_3
+
\sum_{i=1}^{3}
\operatorname{Tr}(\rho\sigma_i)J_i
\right] 
$
\\
\midrule

$\mathcal{G}^{3,3}_{2}(\theta)$ in Eq.~\eqref{eq 33eces22} &
$\displaystyle
\Phi_5(\rho)
=
\cos^2\theta\,\rho
\oplus
\sin^2\theta
\,|2\rangle\langle 2|
$
\\
\midrule

$\mathcal{G}^{3,3}_{3}$ in Eq.~\eqref{eq 33eces3} &
$\displaystyle
\Phi_6(\rho)
=
\frac{1}{2}I_3
-
\frac{1}{2}\rho^{\mathrm{T}}
$, 
\\
\bottomrule 
\end{tabular}%
\end{table}

\begin{corollary}   \label{col tenproee}
    For EE subspaces $\mathcal{G}^{2,n_i}_{m_i}(\theta_i)\subseteq \mathcal{H}_{A_iB_i}$ in Eq.~\eqref{eq neces}, with $m_i\geq2$, $n_i\geq 2m_i$, the tensor product $\otimes_{i=1}^n\mathcal{G}^{2,n_i}_{m_i}(\theta_i)$ is an EE subspace under the bipartition $A_1A_2\cdots A_n:B_1B_2\cdots B_n$ for any $\theta_i\in (0,\pi/4]$, with entanglement $E_f\left(\otimes_{i=1}^n\mathcal{G}^{2,n_i}_{m_i}(\theta_i)\right)=\sum_{i=1}^n H \left(\cos^2\theta_i, \sin^2\theta_i\right)$.
\end{corollary}

The proof is straightforward and we omit it here. Furthermore for the EE subspace $\mathcal{G}^{2,n}_{m}(\theta)$, it exhibits special features. 
Let us recall the definitions of EOF and EC for general mixed states.
The EOF denoted as $E_f$ for any mixed state $\rho$ is defined as
\begin{equation}
\label{eq forent-1}
E_f(\rho)=\min_{\{p_j,|\psi_j\rangle\}}\sum_{j}p_j E_{f}(|\psi_j\rangle),
 \end{equation}
where  the minimum is over all pure-state ensembles \(\{p_j,|\psi_j\rangle\}\) such that \(\rho=\sum_{j}p_j|\psi_j\rangle\langle\psi_j|\).
The EC denoted as $E_c$ equals the regularized form of EOF \cite{Hay01}, 
\begin{equation}    \label{eq EC}
    E_c(\rho) = E_f^\infty(\rho) = \lim_{n\to\infty} \frac{1}{n} E_f\big(\rho^{\otimes n}\big). 
\end{equation}
Corollary \ref{col tenproee}
demonstrates that
for any mixed state $\rho\in {\cal D}(\mathcal{G}^{2,n}_{m}(\theta))$, its EOF is additive. Therefore, for any $ \rho\in {\cal D}(\mathcal{G}^{2,n}_{m}(\theta))$, 
we have 
\begin{equation}
    E_c(\rho)=H (\cos\theta, \sin\theta). 
\end{equation}


\subsection{Constructing tripartite pure states with marginals supported on EE subspaces}
\label{subsec tri}

The EE subspaces for $\mathbb{C}^2\otimes\mathbb{C}^n$ and $\mathbb{C}^3\otimes\mathbb{C}^3$ have been listed in Sec. \ref{sec ee2n} and \ref{sec ee33}. It is therefore interesting to ask whether these results suffice to determine the explicit form of all tripartite pure states in the spaces $\mathbb{C}^2\otimes\mathbb{C}^3\otimes\mathbb{C}^3$ or $\mathbb{C}^3\otimes\mathbb{C}^3\otimes\mathbb{C}^3$ with all bipartite marginals supported on EE subspaces. First, if the pure state is fully separable, then its marginals are obviously all separable and therefore supported on the separable EE subspaces. Second, if the pure is biseparable and its marginals are also supported on the separable EE subspaces, then the pure state must be fully separable. These are the trival cases. For any pure state with all bipartite marginals supported on entangled EE subspaces, then it should be genuine entangled. Here we refer to the first, second and third spaces as $A$, $B$, and $C$ for convenience.

\begin{theorem}
    In $\mathbb{C}^2\otimes\mathbb{C}^3\otimes\mathbb{C}^3$, there exists no tripartite pure state with all marginals supported on entangled EE subspaces. 
\end{theorem}
\begin{proof}
    Since we consider only genuine entangled pure states, we require that $\mathrm{rank}(\rho_A)=2,\ \mathrm{rank}(\rho_B)>1,\ \mathrm{rank}(\rho_C)>1$. Let us discuss the rank of the reduced density matrix $\rho_C$ on subsystem $C$. 
First, when $\mathrm{rank}(\rho_C)=3$, we have $\dim(\mathrm{Ran} (\rho_{AB}))=3$. This requires a three-dimensional EE subspace of $\mathbb{C}^2\otimes\mathbb{C}^3$. However, (1) in the proof of Theorem \ref{le necns} tells us that this is impossible. 
Second, when $\mathrm{rank}(\rho_C)=2$, we have $ \mathrm{Ran} (\rho_{AC}) \subseteq \mathrm{supp}(\rho_A)\otimes\mathrm{supp}(\rho_C) \simeq \mathbb{C}^2\otimes\mathbb{C}^2$,
 where $\mathrm{supp}(\cdot)$ denotes the support of the density operator and $\simeq$ denotes that the two spaces are isomorphic. Nevertheless, there is no two-dimensional EE subspace in $\mathbb{C}^2\otimes\mathbb{C}^2$ by Theorem \ref{la 2cces} (i). 
Therefore there does not exist tripartite pure state whose marginals are all supported on entangled EE subspaces in $\mathbb{C}^2\otimes\mathbb{C}^3\otimes\mathbb{C}^3$. 
\end{proof}

\begin{theorem}
In $\mathbb{C}^3\otimes\mathbb{C}^3\otimes\mathbb{C}^3$, the pure states  with all marginals supported on entangled EE  subspaces is the standard antisymmetric state 
 \begin{equation}   \label{eq 33suponee}
     \sum_{ijk}(-1)^{\epsilon_{ijk}}P_{ijk}(\ket{012})/\sqrt6
 \end{equation}
 under the local unitary equivalence, 
 with the Levi-Civita symbol $\epsilon_{ijk}$ and the symmetric group of degree three $\{P_{ijk}\}$. 
\end{theorem}

\begin{proof}
    Since we consider only genuinely tripartite entangled pure states, we require that $\mathrm{rank}(\rho_A)>1,\ \mathrm{rank}(\rho_B)>1,\ \mathrm{rank}(\rho_C)>1$. We still discuss the rank of the reduced density matrix $\rho_C$ on subsystem $C$. We have two cases namely $\operatorname{rank}\rho_C=2$ or $3$. 

    (1) When $\mathrm{rank}(\rho_C)=3$, we have $\dim(\mathrm{Ran} (\rho_{AB}))=3$. By Theorem \ref{th 33eces23} (ii), the three-dimensional EE subspace of $\mathbb{C}^3\otimes\mathbb{C}^3$ is the unique one in Eq. \eqref{eq 33eces3}. This implies that all marginals of this tripartite state are supported on the spaces in the LU equivalence class of $\mathcal{G}^{3,3}_{3}$. Therefore, 
    it is exactly the state in Eq. \eqref{eq 33suponee}.

    (2) When $\mathrm{rank}(\rho_C)=2$, we have $\dim(\mathrm{Ran} (\rho_{AB}))=2$. Thus, the discussion can be further divided into the 
    two cases. If $\mathrm{rank}(\rho_A)=2$, then $\mathrm{Ran} (\rho_{AC}) \subseteq \mathrm{supp}(\rho_A)\otimes\mathrm{supp}(\rho_C) \simeq \mathbb{C}^2\otimes\mathbb{C}^2 $. However, by (1) in the proof of Theorem \ref{le necns}, this is impossible. If $\mathrm{rank}(\rho_A)=3$,   then $\dim(\mathrm{Ran}(\rho_{BC}))=3$. This requires a three-dimensional EE subspace of $\mathbb{C}^2\otimes\mathbb{C}^3$. However, (1) in the proof of Theorem \ref{le necns} tells us that $\mathbb{C}^2\otimes\mathbb{C}^3$ has no three-dimensional EE subspace. 

   Therefore, in $\mathbb{C}^3\otimes\mathbb{C}^3\otimes\mathbb{C}^3$ systems, the pure state   with all marginals supported on EE subspaces is  that in Eq. \eqref{eq 33suponee} under the local unitary equivalence. 
\end{proof}

The antisymmetric states are important experimentally. Previous studies have proposed linear-optical schemes for preparing multipartite antisymmetric states through interference and coincidence measurements \cite{piccolini25,goyal14}, while experimental work has demonstrated the filtering of high-dimensional two-photon antisymmetric states using Hong-Ou-Mandel interference \cite{zhang16}. 

\subsection{The additivity of EOF for mixed states supported on EE subspaces}
\label{subsec EE EB}

Another subspace named entanglement-breaking (EB) space is also proposed to investigate the additivity of EOF \cite{Vid02}. Specifically, the EOF is additive for states supported on EB subspaces. So the EC of the states in EB subspaces coincides with EOF.

\begin{definition}   \label{def EB}   \rm{ \cite{Vid02}  
We refer to $A$, $B$, $a$ and $b$ as four quantum systems, and a subspace $V \subseteq \mathcal{H}_{AB}$.
Let $|\Psi\rangle_{Vab} \in V \otimes \mathcal{H}_{ab}$ be an arbitrary pure state.
Suppose that tracing out system $B$ destroys all entanglement between $AB$ with $ab$, i.e.,
\begin{equation}    \label{eq:eb-space-def}
\operatorname{Tr}_B\big(|\Psi\rangle_{Vab}\langle\Psi|\big)
= \sum_n q_n |\mu_n\rangle_A \langle\mu_n| \otimes |\nu_n\rangle_{ab}\langle\nu_n|.
\end{equation}
We shall refer to such $V$ as an EB subspace. }
\end{definition}

Below, we take the space $\mathcal{G}^{2,4}_{2,2}(\nu)$ in Eq.~\eqref{eq th97} as an example to check whether an EE space in Secs. \ref{sec ee2n} and \ref{sec ee33} is an EB space.

\begin{example}\rm{
    Let $\mathcal{G}^{2,4}_{2,2}(\nu)\subseteq \mathcal{H}_{AB}$ in Eq.~\eqref{eq th97}. 
    According to Definition \ref{def EB}, we need to consider the state 
    \begin{equation*}
    \begin{split}
        |\Psi\rangle_{ABab}=\frac{1}{\sqrt{2}}(|v_1\rangle \otimes |0_{L}\rangle_{ab}+ |v_2\rangle\otimes |1_{L}\rangle_{ab} )
    \end{split}
    \end{equation*} 
    with $|v_1\rangle=\sqrt{\nu} |00\rangle+ \sqrt{1-\nu} |11\rangle $, $|v_2\rangle=\sqrt{1-\nu}|02\rangle+\frac{|2\nu-1|}{\sqrt{\nu}} |10\rangle+ \sqrt{\frac{(1-3\nu)(\nu-1)}{\nu}} |13\rangle$, and logical basis states $|0_{L}\rangle_{ab}:= |00\rangle_{ab}$ and $|1_{L}\rangle_{ab}:= |11\rangle_{ab}$. 
    Then
    \begin{eqnarray*}        \rho_{Aab}^{\Psi}&=&\mathrm{Tr}_B(|\Psi\rangle_{ABab}\langle\Psi|)\\
    &=&\frac{1}{2}\begin{pmatrix}
        \nu&0&0&2\nu-1\\
        0&1-\nu&0&0\\
        0&0&1-\nu&0\\
        2\nu-1&0&0&\nu
    \end{pmatrix}. 
    \end{eqnarray*}
    The partial transposition with respect to the system $ab$ of $\rho_{Aab}^{\Psi}$ is 
    \begin{eqnarray*}
                   (\rho_{Aab}^{\Psi})^{\mathrm{T}_{ab}}&= &\mathrm{Tr}_B(|\Psi\rangle_{ABab}\langle\Psi|)\\
                   &=&\frac{1}{2}\begin{pmatrix}
        \nu&0&0&0\\
        0&1-\nu&2\nu-1&0\\
        0&2\nu-1&1-\nu&0\\
        0&0&0&\nu
    \end{pmatrix}, 
    \end{eqnarray*}
    whose eigenvalues are $\lambda_{1}=\lambda_{2}=\lambda_{3}=\frac{\nu}{2}$ and $\lambda_{4}=\frac{2-3\nu}{2}$. Thus, $(\rho_{Aab}^{\Psi})^{\mathrm{T}_{ab}}$ is positive semidefinite precisely when $\nu\in \left[1/3,2/3\right]$. As $\rho_{Aab}^{\Psi}$ is a positive partial transpose (PPT) state on $\mathbb{C}^2 \otimes \mathbb{C}^2$, it must be separable under $A|ab$ partition \cite{hhh96}. This implies that the space $\mathcal{G}^{2,4}_{2,2}(\nu)$ in Eq.~\eqref{eq th97} is a EB space only when $\nu\in \left[1/3,2/3\right]$, but not when $\nu \in \left(2/3,1\right)$. }
\end{example}
In addition, one can directly apply Lemma 6 in Ref. \cite{zl19} for the space $\mathcal{G}^{3,3}_{2,1}$ in Eq. \eqref{eq 33eces21}; and apply Lemma 9 (iii) in Ref. \cite{zl19} for the space $\mathcal{G}^{3,3}_{3}$ in Eq. \eqref{eq 33eces3} to check whether they are EB subspaces or not. 
As a result, we find only $\mathcal{G}^{2,4}_{2,2}(\nu)$ in Eq.~\eqref{eq th97}, $ \mathcal{G}^{2,n}_{m}(\theta)$ in Eq.~\eqref{eq neces}, and $\mathcal{G}^{2,3}_{2}$ in Eq.~\eqref{eq th84} are both EE and EB spaces. Therefore
the EOF of mixed states supported on these subspaces are additive.
More specifically, we have for all $\rho \in {\cal D} (\mathcal{G}^{2,3}_{2})$,
\begin{equation}
\begin{array}{rcl}
E_c(\rho)&=&H(\frac{2}{3}, \frac{1}{3}),
\end{array}
\end{equation}
and for all $ \rho \in {\cal D} (\mathcal{G}^{2,4}_{2,2}(\nu))$ with $\nu\in \left[\frac{1}{3},\frac{2}{3}\right]$, 
\begin{equation}
\begin{array}{rcl}
E_c(\rho)&=&H(\nu, 1-\nu).
\end{array}
\end{equation}


\subsection{The equal block-coherence subspace}
\label{subsec ebc}

Block coherence is an important bridge in the resource theory of coherence for generalized measurements \cite{xu20}. It is specially suitable for experimentally describing coarse-grained quantum measurements, such as degenerate observables, and experimental scenarios in which microscopic states cannot be fully distinguished \cite{chen23,mani24}. 
In $\mathbb{C}^{d}$,  we denote the orthogonal projective measurement $P=\{P_i\}$ with $P_iP_j=\delta_{ij}P_i$, $P_i^\dagger=P_i$, $\sum_i P_i =I$, $\mathrm{rank}(P_i)\geq 1$.

\begin{definition}
    A linear subspace $\mathcal{V}_{m}^{d} \subseteq \mathbb{C}^{d}$ is said to be an $m$-dimensional equal-block coherence (EBC) subspace with respect to orthogonal projective measurement $P$ if every state of this subspace has the same amount of block coherence. The block coherence of EBC subspace $\mathcal{V}_{m}^{d}$ is defined as that of pure states and denoted by  $C(\mathcal{V}_{m}^{d}|P)$.
\end{definition}

For convenience, we adopt the  block coherence $C$ for pure state  as  \cite{Aberg,bis2019}, 
\begin{equation}    \label{eq Crel}
    C(|\psi\rangle\ |\ P)=\sum_i S(P_i|\psi\rangle \langle\psi| P_i),
\end{equation}
with $S(\cdot)$ the von Neumann entropy.
In  $\mathbb{C}^{2m}$, if we choose the orthogonal projective measurement $P=\{P_1, P_2\}$ with projection operators
\begin{equation}
P_1 =
\sum_{j=0}^{m-1}
|2j\rangle\langle 2j|,\ 
P_2
=
\sum_{j=0}^{m-1}
|2j+1\rangle\langle 2j+1|,
\end{equation}
then 
 \begin{equation}
\begin{split}
        \mathcal{V}_{m}^{2m}(\theta) = \mathrm{span}\{&\cos\theta\ket{2j}+\sin\theta\ket{2j+1}\}_{j=0}^{m-1}, 
\end{split}
    \end{equation}
with $\theta\in(0,\pi/4]$, is an $m$-dimensional EBC subspace with $C\left(\mathcal{V}_{m}^{2m}(\theta)|P\right)=H\left(\cos^2 \theta, \sin^2 \theta\right)$.

Coherence can be interpreted as the quantum uncertainty of measurement acting on the quantum states.
For the projective measurement $P$ and quantum state $\rho$,
the intrinsic randomness of the projective measurement outcome conditioned on any quantum adversary is quantified by \cite{yuan19,dai23} 
\begin{equation}
    R_q(\rho|P)  =\sum_i S(P_i\rho P_i)  - S(\rho),
\end{equation} 
while the intrinsic randomness of the projective measurement outcome conditioned on any classical adversary with independent measurements is quantified by 
\begin{equation}
R_c(\rho|P)  =\min_{\{p_j,|\psi_j\rangle\}}\sum_{j}p_j \left(\sum_i S(P_i|\psi_j\rangle\langle\psi_j| P_i) \right),
\end{equation}
with minimum running over all pure-state ensembles of \(\rho=\sum_{j}p_j|\psi_j\rangle\langle\psi_j|\).
For any mixed state $\rho\in {\cal D}(\mathcal{V}_{m}^{2m}(\theta))$, its intrinsic randomness $R_c(\rho|P)=H\left(\cos^2 \theta, \sin^2 \theta\right)$ is a constant and $ R_q(\rho|P)=H\left(\cos^2 \theta, \sin^2 \theta\right)-S(\rho)$ is also computable for given eigenvalues of $\rho$.

\section{Conclusions}

As a summary, we have proposed the notion of EE subspace, in which all pure states possess the same amount of entanglement.  
For any EE subspace, the amount of entanglement of the mixed states spanning
on them are also constant for entanglement measures in terms of convex roof construction.
In another word, the entanglement of these mixed states can not be increased assisted by another party’s
local operations and classical communications operationally.

We have characterized the completely separable subspaces and the maximally entangled subspace of $\mathbb{C}^m\otimes \mathbb{C}^n$. We have also identified  all EE subspaces of $\mathbb{C}^2\otimes \mathbb{C}^n$ and $\mathbb{C}^3\otimes \mathbb{C}^3$. The existence and structures of EE subspaces in  $\mathbb{C}^{m}\otimes \mathbb{C}^{n}$ or even multipartite system are still unknown. The properties of EE subspaces also deserve to explore. 
The investigation of EE subspace not only reveals the intrinsic feature of entanglement, but also useful to some other concerned questions, such as the additivity of EOF and the analysis of EC. This work  may be also benefit to other resource theory.

\section*{Acknowledgment}

In this project, all primary ideas and most proof strategies were not AI-generated. The proof methods for Theorem \ref{le necns}, Lemma \ref{th 33eces23}, and for unitary covariance of channel $\Phi_4$ in TABLE \ref{tab:EE_channel} were assisted by AI, which was also used for general checking. 
M. J. Zhao thanks the center for Quantum Information, Institute for Interdisciplinary Information Sciences, Tsinghua University for hospitality. This work is supported by the National Natural Science Foundation of China under grant Nos. 12171044 and 12471427.

                          
\section*{Appendix}
\appendix

\section{The proof of Theorem \ref{le sep}}
\label{app:col nsep}
      
    For any completely separable subspace $\mathcal{S} \subseteq  \mathcal{H}_n$,
    let $|\varphi_1\rangle=|u_1\rangle \otimes |v_1\rangle $ and $|\varphi_2\rangle= |u_2\rangle \otimes |v_2\rangle $ with $|u_1\rangle, \ |u_2\rangle \in \mathbb{C}^{d_1} $ and $|v_1\rangle, \ |v_2\rangle \in \mathcal{H}_{n-1}$ be any two states in $\mathcal{S}$. Then 
    \begin{equation}   \label{eq ef}
        |u_1\rangle \otimes |v_1\rangle + |u_2\rangle \otimes |v_2\rangle=|e\rangle \otimes |f\rangle
    \end{equation}
    for some $|e\rangle \in \mathbb{C}^{d_1}$ and $|f\rangle \in \mathcal{H}_{n-1}$, which is also a separable state in $\mathbb{C}^{d_1} \otimes \mathcal{H}_{n-1}$. Eq. \eqref{eq ef} implies that $|v_1\rangle$ and $|v_2\rangle$ are linearly dependent when $|u_1\rangle$ and $|u_2\rangle$ are linearly independent, or $|u_1\rangle$ and $|u_2\rangle$ are linearly dependent when $|v_1\rangle$ and $|v_2\rangle$ are linearly independent. That is, 

    (1) $\mathcal{S} \subseteq \mathbb{C}^{d_1} \otimes |\phi_1\rangle$ with $|\phi_1\rangle = |w_2\rangle \otimes |w_3\rangle \otimes \cdots \otimes |w_n\rangle \in \mathbb{C}^{d_2} \otimes \mathbb{C}^{d_3} \otimes \cdots \otimes \mathbb{C}^{d_n}$ or 
    
    (2) $\mathcal{S} \subseteq |w_1\rangle \otimes (\mathbb{C}^{d_2} \otimes \cdots \otimes \mathbb{C}^{d_n})$ with $|w_1\rangle \in \mathbb{C}^{d_1}$. 

    For case (2), we proceed with further bipartite partitions of $\mathcal{H}_{n-1}$ and repeat the same procedure, which finally yields Eq. \eqref{eq multisep}. 
    

    


\section{The proof of Theorem \ref{th emesmn}}
\label{app:th emesmn}
We consider the two-dimensional maximally entangled subspaces $\mathcal{G}_{2}^{d_1,d_2}=\mathrm{span}\{|\gamma_{1}\rangle,\ |\gamma_{2}\rangle\}$ of $\mathbb{C}^{d_1} \otimes \mathbb{C}^{d_2}$ with $d_1<d_2$. Without loss of generality, we set the first basis vector in its Schmidt form $|\gamma_{1}\rangle=\frac{1}{\sqrt{d_1}}\sum_{i=0}^{d_1-1}|i,i\rangle$, whose corresponding $d_1 \times d_2$ block matrix is denoted by $M_{1}=\begin{bmatrix}
    \frac{1}{\sqrt{d_1}}I_{d_1} &  \boldsymbol{0}_{d_1,d_2-d_1}  
    \end{bmatrix}$. The second basis vector is chosen as $|\gamma_{2}\rangle$ with its associated $d_1 \times d_2$ block matrix denoted by $M_{2}=\begin{bmatrix}
    A_{d_1,d_1} & B_{d_1,d_2-d_1} 
    \end{bmatrix}$. Then any pure state $|\psi^{\mathrm{any}}\rangle$ in the space $\mathcal{G}_{2}^{d_1,d_2}$ has the $d_1 \times d_2$ matrix representation $M^{\mathrm{any}}=\frac{1}{\sqrt{1+r^2}}(M_{1}+e^{\mathrm{i}\theta}rM_{2})$ for any $\theta,r$. The reduced density matrix of the state $|\psi^{\mathrm{any}}\rangle$ on subsystem $A$ is 
    \begin{equation}    \label{eq medet2}
    \begin{split}
        \rho_A^{\mathrm{any}}&=M^{\mathrm{any}}(M^{\mathrm{any}})^{\dagger}\\
        &=\frac{1}{d_1}I_{d_1}+\frac{1}{1+r^2}\left(e^{\mathrm{i}\theta}rM_{2}M_{1}^{\dagger}+e^{-\mathrm{i}\theta}rM_{1}M_{2}^{\dagger}\right). 
    \end{split}
    \end{equation}
    Since $\mathcal{G}_{2}^{d_1,d_2}$ is maximally entangled subspace, Eq. \eqref{eq medet2} must equal $\frac{1}{d_1}I_{d_1}$ for any $r,\theta \in \mathbb{R}$. From this, we obtain $M_{2}M_{1}^{\dagger}=\boldsymbol{0}$, which implies $A_{d_1,d_1}=\boldsymbol{0}$, and $M_{2}M_{2}^{\dagger}=B_{d_1,d_2-d_1}B_{d_1,d_2-d_1}^{\dagger}=\frac{1}{d_1}I_{d_1}$, i.e., $\left(B_{d_1,d_2-d_1}B_{d_1,d_2-d_1}^{\dagger}\right)_{i,j}=\sum_{k=0}^{d_2-d_1-1}b_{ik}b_{jk}^*=\frac{1}{d_1}\delta_{ij}$ 
    with $\delta_{ij}$ Kronecker delta for $i,j=0,1,\cdots,d_1-1$. It follows that $B_{d_1,d_2-d_1}$ is required to contain $d_1$ mutually orthogonal distinct rows. Let the $i$-th row of $B_{d_1,d_2-d_1}$ be $\alpha_i$. Then $\sum_{i=1}^{d_1}k_i\alpha_i^{\dagger}=0$ holds if and only if $k_i=0,\ i=1,2,\cdots,d_1$. This requires that the coefficient matrix $(\alpha_1^{\dagger},\ \alpha_2^{\dagger},\ \cdots,\ \alpha_{d_1}^{\dagger})$ of the corresponding system of linear equations satisfies $\mathrm{rank}\left(\alpha_1^{\dagger},\ \alpha_2^{\dagger},\ \cdots,\ \alpha_{d_1}^{\dagger}\right)=d_1$. Note that the condition $\mathrm{rank}\left(\alpha_1^{\dagger},\ \alpha_2^{\dagger},\ \cdots,\ \alpha_{d_1}^{\dagger}\right)\leq\min \{d_1,\ d_2-d_1 \}$. If $d_2-d_1<d_1$, then there do not exist $d_1$ mutually orthogonal distinct rows, and consequently $|\gamma_{2}\rangle$ does not exist. If $d_2-d_1\geq d_1$, then $\mathrm{rank}(B_{d_1,d_2-d_1})=d_1$ is required. 
    Performing the singular value decomposition of the full rank matrix $B_{d_1,d_2-d_1}$ yields 
    \begin{equation*}
        B_{d_1,d_2-d_1} = W_1\begin{bmatrix}
    \frac{1}{\sqrt{d_1}}I_{d_1} &  \boldsymbol{0}_{d_1,d_2-2d_1} 
    \end{bmatrix}W_2^{\mathrm{T}}, 
    \end{equation*}
    where $W_1 \in U(d_1)$ and $W_2\in U(d_2-d_1)$. Hence, let 
    \begin{equation*}
       \ V=\begin{pmatrix}
            W_1 & \boldsymbol{0}\\
            \boldsymbol{0} & W_2
        \end{pmatrix}. 
    \end{equation*}
    Then, we have 
    \begin{equation*}
        W_1 M_{2}V^{\mathrm{T}}= \begin{bmatrix}
            \boldsymbol{0}_{m} &   \frac{1}{\sqrt{d_1}}I_{d_1} & \boldsymbol{0}_{d_1,d_2-2d_1} 
        \end{bmatrix}, 
    \end{equation*}
    which leads to $\mathcal{G}_{2}^{d_1,d_2} \sim_{\mathrm{LU}} \mathrm{span} \left\{ |\gamma_{1}\rangle,\ |\gamma_{2}\rangle  \right\}$ with $|\gamma_{k}\rangle=\frac{1}{\sqrt{d_1}}\sum_{i=0}^{d_1-1}|i,i+(k-1)d_1\rangle$ for $k=1,2$. By applying the above results, if $d_2=d_1q+r,\ 0\leq r<d_1$ then the maximal dimensional maximally entangled subspace is $\mathcal{G}_{q}^{d_1,d_2}$ in Eq. \eqref{eq mesmn}.


\section{The proof of Theorem \ref{la 2cces}} 
\label{app:A}

Before the proof of Theorem \ref{la 2cces}, we need a lemma below. 

\begin{lemma}   \label{le chalue}
    
    For two sets of Kraus operators $\{K_i\}_{i=0}^{m-1}$ and $\{L_j\}_{j=0}^{n-1}$ representing the same quantum channel, there exists a unitary matrix $U$ of dimension $\max\{m,n\}$ such that $\sum_{j=0}^{n-1}L_j|\alpha\rangle \otimes |j\rangle = (I \otimes U) \left(\sum_{i=0}^{m-1}K_i|\alpha\rangle \otimes |i\rangle\right)$ for any $|\alpha\rangle \in \mathbb{C}^n$. 
\end{lemma}
\begin{proof}
    By appending zero operators to the shorter sequence of Kraus operators, we can ensure $m=n$. Then, two sets of Kraus operators, $\{K_i\}_{i=0}^{m-1}$ and $\{L_j\}_{j=0}^{n-1}$, describe the same channel if and only if they are unitarily related, which means that there exists a unitary matrix $U=(u_{ji})_{n \times n}$ with $L_j=\sum_{i=0}^{n-1}u_{ji}K_i$ \cite{Nie10}. It follows that 
\begin{eqnarray*}
    \sum_{j=0}^{n-1}L_j|\alpha\rangle \otimes |j\rangle 
    = (I \otimes U) \left(\sum_{i=0}^{m-1}K_i|\alpha\rangle \otimes |i\rangle\right). 
\end{eqnarray*}
That is, $\sum_{j=0}^{n-1}L_j|\alpha\rangle \otimes |j\rangle $ and $\sum_{i=0}^{n-1}K_i|\alpha\rangle \otimes |i\rangle$ are LU equivalent. 
\end{proof}

Now we are ready to prove Theorem \ref{la 2cces}. 

By Lemma \ref{le ces}, the nontrivial completely entangled subspace of $\mathbb{C}^2 \otimes \mathbb{C}^n$ exists only when $n\geq 3$. Let $\{|\gamma_1\rangle,\ |\gamma_2\rangle\}$ be an orthonormal basis of a two-dimensional entangled EE subspace, where the two basis vectors can be written as 
\begin{equation}   \label{eq gamma12V01}
    |\gamma_1\rangle = \sum_{i=0}^{n-1}K_i|0\rangle \otimes |i\rangle,\quad  |\gamma_2\rangle = \sum_{i=0}^{n-1}K_i|1\rangle \otimes |i\rangle 
\end{equation} 
with $\sum_{i=0}^{n-1}K_i^{\dagger}K_i=I$. 
We consider the channel $\Phi(\rho)=\mathrm{Tr}_B(V\rho V^{\dagger})$ corresponding to this EE subspace. 
Additionally, the output state of the channel \(\Phi\) can be written as $\Phi(\rho)=\frac{I+(\boldsymbol{f}+F\boldsymbol{r})\cdot\boldsymbol{\sigma}}{2}$, 
where \(\boldsymbol{f}\in\mathbb{R}^3\), \(F\) is a real \(3\times3\) matrix, \(\boldsymbol{r}\) is the Bloch vector, and \(\boldsymbol{\sigma}=(\sigma_1,\sigma_2,\sigma_3)\) is the Pauli vector \cite{mb02}. The eigenvalues of \(\Phi(\rho)\) are $\lambda_{\pm}=\frac{1\pm|\boldsymbol{f}+F\boldsymbol{r}|}{2}$, where $|\cdot| $ denotes the Euclidean norm. 
According to Lemma \ref{le eiff}, the entanglement of two bipartite pure states are equal if and only if $|\boldsymbol{f}+F \boldsymbol{r}|$ is constant for any $\boldsymbol{r} \in \mathbb{R}^3$ with $|\boldsymbol{r}|=1$. In other words, 
\begin{equation}  \label{eq Gr}
    |\boldsymbol{f}+F \boldsymbol{r}|^2=\boldsymbol{f}^{\mathrm{T}}\boldsymbol{f}+2\boldsymbol{f}^{\mathrm{T}}F\boldsymbol{r}+\boldsymbol{r}^{\mathrm{T}}F^{\mathrm{T}}F\boldsymbol{r} \triangleq G(\boldsymbol{r})
\end{equation}
is constant. It follows that $G(\boldsymbol{r})=G(-\boldsymbol{r})$, hence $\boldsymbol{f}^{\mathrm{T}}F=\boldsymbol{0}^{\mathrm{T}}$. At this point, $G(\boldsymbol{r})=\boldsymbol{f}^{\mathrm{T}}\boldsymbol{f}+\boldsymbol{r}^{\mathrm{T}}F^{\mathrm{T}}F\boldsymbol{r}$. Thus, \(G(\boldsymbol{r})\) is constant if and only if
\begin{equation}
    \label{eq matrcons}
    \boldsymbol{r}^{\mathrm{T}}F^{\mathrm{T}}F\boldsymbol{r}=\nu,
\end{equation}
where \(\nu\) is a constant. Now take the standard basis vectors $\boldsymbol{e_i}$ in $\mathbb{R}^3$, with $|\boldsymbol{e_i}|^2=1,\ i=1,2,3$. 
Substituting $\boldsymbol{e_i}$ and $\frac{\boldsymbol{e_i}+\boldsymbol{e_j}}{\sqrt{2}}$ into Eq. \eqref{eq matrcons} gives $(F^{\mathrm{T}}F)_{ii}=\nu$ and $(F^{\mathrm{T}}F)_{ij}=0,\ i\neq j$, i.e., $F^{\mathrm{T}}F=\nu I_3$. Therefore, since $G(\boldsymbol{r})$ is constant, we obtain $\boldsymbol{f}^{\mathrm{T}}F=\boldsymbol{0}^{\mathrm{T}}$ and $F^{\mathrm{T}}F=\nu I_3$. Then, there are two cases (1) and (2) below, in terms of $\nu=0$ or not. 

(1) If $\nu=0$, then $F=\boldsymbol{0}$. Under this condition,  $\Phi(\rho)=\frac{I+\boldsymbol{f}\cdot\boldsymbol{\sigma}}{2}$
for any pure qubit state \(\rho\), which is a fixed state denoted by \(\tau\). From this, it follows that 
\begin{equation}   \label{eq 1phi}
    \Phi(|0\rangle\langle0|)=\Phi(|1\rangle\langle1|)=\tau,\ \Phi(|0\rangle\langle1|)=\Phi(|1\rangle\langle0|)=\boldsymbol{0}. 
\end{equation}
The Choi matrix of $\Phi$ is then 
\begin{eqnarray*}
    C(\Phi)=\sum_{i,j=0}^1|i\rangle\langle j| \otimes \Phi(|i\rangle\langle j|)=I_2 \otimes \tau, 
\end{eqnarray*}
leading to $ \mathrm{rank}( C(\Phi))=\mathrm{rank}(I_2)\cdot\mathrm{rank}(\tau)$. The two eigenvalues of $\tau$ are $\lambda_+=\frac{1+|\boldsymbol{f}|}{2}$ and $\lambda_-=\frac{1-|\boldsymbol{f}|}{2}$. When \(\lvert\boldsymbol{f}\rvert=1\), however, the bipartite pure state associated with \(\tau\) is separable. Thus, \(\mathrm{rank}(\tau)=2\), which directly yields \(\mathrm{rank}(C(\Phi))=4\). As a result, at least four Kraus operators are needed to describe this quantum channel \cite{aubrun17}. Hence, this case does not exist when $n=3$. 

When $n \geq 4$, there exists such a channel $\Phi$, and the output state $\tau$ can be diagonalized by a unitary transformation, taking the form $\cos ^2\theta|0\rangle\langle0|+\sin^2 \theta|1\rangle\langle1|$. Hence, we have 
\begin{eqnarray*}
    &&V|0\rangle=\cos \theta|0,x_0\rangle+\sin \theta|1,x_1\rangle,\\
    &&V|1\rangle=\cos \theta|0,y_0\rangle+\sin \theta|1,y_1\rangle 
\end{eqnarray*}
for some states $|x_0\rangle, |x_1\rangle, |y_0\rangle, |y_1\rangle \in \mathbb{C}^n$. 
By $\Phi(|0\rangle\langle1|)=\boldsymbol{0}$ in Eq. \eqref{eq 1phi}, we can deduce that $\langle x_0|y_0\rangle=\langle x_0|y_1\rangle=\langle x_1|y_0\rangle=\langle x_1|y_1\rangle=0$. Therefore, $|x_0\rangle,\ |x_1\rangle,\ |y_0\rangle,\ |y_1\rangle$ can be chosen as any four basis vectors from the basis set of $\mathbb{C}^n$, which leads to 
\begin{eqnarray*}
    &&V|0\rangle=\cos \theta|00\rangle+\sin \theta|11\rangle,\\
    &&V|1\rangle=\cos \theta|02\rangle+\sin \theta|13\rangle
\end{eqnarray*}
up to LU equivalence. Eq. \eqref{eq th96} then follows. 

(2) If $\nu \neq 0$, then $\boldsymbol{f}=0$ and $F=\sqrt{\nu}O$, where $O$ is a three-dimensional real orthogonal matrix. Hence, $\det O = \pm 1$. 

When $\det O=1$ holds, subsystem $A$ can be transformed under LU operations to $\Phi_1(\rho)=\frac{I+\sqrt{\nu}\boldsymbol{r}\cdot\boldsymbol{\sigma}}{2}$, i.e., $\Phi_1: (r_1,\ r_2,\ r_3) \rightarrow \sqrt{\nu} (r_1,\ r_2,\ r_3)$. It is straightforward to verify that this is a unital qubit channel. Based on this and Lemma \ref{le chalue}, we can assume that the channel $\Phi'$ is expressed in terms of Kraus operators $\{K_i\}$\cite{md23}, where 
\begin{equation}   \label{eq Ki}
    \begin{split}
    &K_0=\sqrt{p_0}I,\ K_1=\sqrt{p_1}\sigma_1,\ K_2=\sqrt{p_2}\sigma_2,\ K_3=\sqrt{p_3}\sigma_3,\\
     &K_4=\boldsymbol{0},\ \cdots,  \ K_{n-1}=\boldsymbol{0}
    \end{split}
\end{equation}
with $\sum_{k=0}^{3}p_k=1$. Then the channel $\Phi_1$ can be written as 
\begin{equation}
    \Phi'(\rho)=p_0 \rho + p_1\sigma_1 \rho \sigma_1 + p_2 \sigma_2 \rho \sigma_2 + p_3 \sigma_3 \rho \sigma_3, 
\end{equation}
where 
\begin{eqnarray*}
    &&\sigma_1 \rho \sigma_1 =\frac{1}{2}(I+ r_1 \sigma_1- r_2 \sigma_2- r_3 \sigma_3), \\
    &&\sigma_2 \rho \sigma_2 =\frac{1}{2}(I- r_1 \sigma_1+ r_2 \sigma_2- r_3 \sigma_3), \\
    &&\sigma_3 \rho \sigma_3 =\frac{1}{2}(I- r_1 \sigma_1- r_2 \sigma_2+ r_3 \sigma_3). 
\end{eqnarray*}
Thus, we have 
\begin{equation}    \label{eq p1234}
    \begin{split}
    &p_0+p_1-p_2-p_3=\sqrt{\nu},\\
    &p_0-p_1+p_2-p_3=\sqrt{\nu},\\
    &p_0-p_1-p_2+p_3=\sqrt{\nu}. 
    \end{split}
\end{equation}
Let $p_0=a$, $p_1=b$. From the above system of equations, we obtain $p_1=p_2=p_3=b$, which further yields $a+3b=1$ and $a-b=\sqrt{\nu}$ i.e., $a=\frac{1+3\sqrt{\nu}}{4}$ and $b=\frac{1-\sqrt{\nu}}{4}$ with $0\leq \nu <1$. Therefore, substituting $p_0=a$ and $p_1=p_2=p_3=b$ into Eq. \eqref{eq Ki} and combining with Eq. \eqref{eq gamma12V01}, we obtain 
\begin{eqnarray*}
  &&V|0\rangle=\sqrt{a}|00\rangle+\sqrt{b}|11\rangle+\mathrm{i}\sqrt{b}|12\rangle+\sqrt{b}|03\rangle,\\
  &&V|1\rangle=\sqrt{a}|10\rangle+\sqrt{b}|01\rangle-\mathrm{i}\sqrt{b}|02\rangle-\sqrt{b}|13\rangle,
\end{eqnarray*}
with $\mathrm{i}$ the imaginary unit.
According to Eq. \eqref{eq gamma12V01}, the number of nonzero Kraus operators in the sequence $\{K_i\}$ equals the dimension $n$ of the space of system $B$. However, by Eq. \eqref{eq p1234}, among $p_0$, $p_1$, $p_2$, and $p_3$, it is impossible that exactly one of them is zero. Therefore, when $n=3$, EE subspace does not exist. When $n \geq 4$, the EE space $\mathrm{span}\{V|0\rangle,\ V|1\rangle\}$ is LU equivalent to $\mathcal{G}^{2,4}_{2,2}(\nu)$ with $\frac{1}{2}\leq\nu<1$ in Eq. \eqref{eq th97}. 

When $\det O=-1$, subsystem $A$ can be transformed under LU equivalence to $\Phi_2': (r_1,\ r_2,\ r_3) \rightarrow -\sqrt{\nu} (r_1,\ r_2,\ r_3)$ or $\Phi_2'': (r_1,\ r_2,\ r_3) \rightarrow \sqrt{\nu} (r_1,\ -r_2,\ r_3)$, where $\Phi_2'$ and $\Phi_2''$ are both unital qubit channels. Based on this and Lemma \ref{le chalue}, we can assume that the channels $\Phi_2'$ and $\Phi_2''$ are expressed in terms of Kraus operators sequences $\{L_i'\}$ and $\{L_i''\}$, respectively, where 
\begin{equation*}
    \begin{split}
    &L_0'=\sqrt{q_0'}I,\ L_1'=\sqrt{q_1'}\sigma_1, L_2'=\sqrt{q_2'}\sigma_2,\ L_3'=\sqrt{q_3'}\sigma_3,\\
    &L_4= \boldsymbol{0},\ \cdots,\ L_{n-1}=\boldsymbol{0}
    \end{split}
\end{equation*}
with $\sum_{k=0}^{3}q_k'=1$
and 
\begin{equation*}
    \begin{split}
    &L_0''=\sqrt{q_0''}I,\ L_1''=\sqrt{q_1''}\sigma_1, L_2''=\sqrt{q_2''}\sigma_2,\ L_3''=\sqrt{q_3''}\sigma_3,\\
    &L_4= \boldsymbol{0},\ \cdots,\ L_{n-1}=\boldsymbol{0}
    \end{split}
\end{equation*}
with $\sum_{k=0}^{3}q_k''=1$. 
Similar to the case of $\det O=1$, for $\Phi_2'$, we have 
\begin{equation*}   
\begin{split}
    &q_0'+q_1'-q_2'-q_3'=-\sqrt{\nu},\\
    &q_0'-q_1'+q_2'-q_3'=-\sqrt{\nu},\\
    &q_0'-q_1'-q_2'+q_3'=-\sqrt{\nu}, 
\end{split}
\end{equation*}
which requires $-\sqrt{\nu}=1$, a contradiction. Hence, $\Phi_2'$ must be discarded. For $\Phi_2''$, we have 
\begin{equation}   \label{eq q1234}
\begin{split}
    &q_0''+q_1''-q_2''-q_3''=\sqrt{\nu},\\
    &q_0''-q_1''+q_2''-q_3''=-\sqrt{\nu},\\
    &q_0''-q_1''-q_2''+q_3''=\sqrt{\nu}. 
\end{split}
\end{equation}
Let $q_0''=c$, $q_2''=d$. From the system of equations in Eq. \eqref{eq q1234}, we obtain $q_0''=q_1''=q_3''=c$, which further yields $c=\frac{1+\sqrt{\nu}}{4}$ and $d=\frac{1-3\sqrt{\nu}}{4}$  with $0\leq\nu\leq\frac{1}{9}$. We therefore obtain 
\begin{equation}   \label{eq V1V2}
\begin{split}
    &V|0\rangle=\sqrt{c}|00\rangle+\sqrt{c}|11\rangle+\mathrm{i}\sqrt{d}|12\rangle+\sqrt{c}|03\rangle,\\
  &V|1\rangle=\sqrt{c}|10\rangle+\sqrt{c}|01\rangle-\mathrm{i}\sqrt{d}|02\rangle-\sqrt{c}|13\rangle.
\end{split}
\end{equation}
When $n=3$, we can take $d=0$, $c=\frac{1}{3}$. Then, up to LU equivalence, Eq. \eqref{eq th84} follows. When $n \geq 4$, the EE space $\mathrm{span}\{V|0\rangle,\ V|1\rangle\}$ is LU equivalent to $\mathcal{G}^{2,4}_{2,2}(\nu)$ with $\frac{1}{3}\leq\nu\leq\frac{1}{2}$ in Eq. \eqref{eq th97}. 

A further step is to test the LU equivalence of the four classes of spaces given in Eqs. \eqref{eq th84}, \eqref{eq th96}, and \eqref{eq th97}. It is easy to check $\mathcal{G}^{2,4}_{2,3}(\mu)$ in Eq. \eqref{eq th97} is LU equivalent to $\mathcal{G}^{2,3}_{2}$ in Eq. \eqref{eq th84} when $\nu=\frac{1}{3}$. The problem of determining whether the spaces are LU equivalent can be reduced to checking whether the corresponding projectors are LU equivalent. The projectors onto these two spaces are respectively 
$ P_{\mathcal{G}^{2,4}_{2,1}} = |u_1\rangle\langle u_1|+|u_2\rangle\langle u_2|$ and $P_{\mathcal{G}^{2,4}_{2,2}}=|v_1\rangle\langle v_1|+|v_2\rangle\langle v_2|$, where the vectors $|u_1\rangle,\ |v_1\rangle$ denote the first basis vectors of the spaces $ \mathcal{G}^{2,4}_{2,1}(\theta),\ \mathcal{G}^{2,4}_{2,2}(\nu)$, and the vectors $|u_2\rangle,\ |v_2\rangle$ denote their second basis vectors, respectively. Their reduced operators on subsystem $A$ are 
\begin{equation*}
    \mathrm{Tr}_{B}\left(P_{\mathcal{G}^{2,4}_{2,1}}(\theta)\right) = 2\cos^2 \theta |0\rangle\langle0|+2\sin^2\theta|1\rangle\langle1|
\end{equation*}
with eigenvalues $2\cos^2\theta$ and $ 2\sin^2\theta$, 
\begin{equation*}
    \mathrm{Tr}_{B}\left(P_{\mathcal{G}^{2,4}_{2,2}}(\nu)\right) = |0\rangle\langle0|+|1\rangle\langle1|
\end{equation*}
with two identical eigenvalues of $1$. Therefore, only when these two reduced operators have the same eigenvalues, i.e., $\theta=\frac{\pi}{4}$, it is possible that the space $\mathcal{G}^{2,4}_{2,1}(\theta) $ is locally unitarily equivalent to $\mathcal{G}^{2,4}_{2,2}(\nu)$. In this case, $\mathcal{G}^{2,4}_{2,1}(\frac{\pi}{4}) \sim_{\mathrm{LU}} \mathrm{span} \left\{ \frac{1}{\sqrt{2}} (|00\rangle+ |11\rangle),\ \frac{1}{\sqrt{2}} (|02\rangle+ |13\rangle) \right\}$ is a maximally entangled subspace.

\section{The proof of Theorem \ref{le necns}}
\label{app:le necns}
(1) Consider the three-dimensional entangled EE subspaces of $\mathbb{C}^2 \otimes \mathbb{C}^n$. By Lemma \ref{le ces}, the three-dimensional completely entangled subspace of $\mathbb{C}^2 \otimes \mathbb{C}^n$ exists only when $n\geq 4$. Let the three-dimensional EE subspaces be $\cG^{2,n}_3=\mathrm{span}\{|x_0\rangle,\ |x_1\rangle,\ |x_2\rangle \} $. The set of all two-dimensional EE subspaces $\cG^{2,n}_2$ of this subspace, denoted by $G_2(\cG^{2,n}_3)$, is a subset of the Grassmann manifold \cite{Lee13}. $G_2(\cG^{2,n}_3)$ is connected \cite{Lee13}, since every pair of two-dimensional EE subspaces $\cG_0$ and $\cG_1$ in $G_2(\cG^{2,n}_3)$ can be joined by a path in $G_2(\cG^{2,n}_3)$. For example, if $\cG_0=\mathrm{span}\{|x_0\rangle,\ |x_1\rangle\} $ and $\cG_1=\mathrm{span}\{|x_0\rangle,\ |x_2\rangle\} $ in $G_2(\cG^{2,n}_3)$, there exists a one-parameter family of two-dimensional EE subspaces 
\begin{equation*}
    \cG_t=\mathrm{span}\left\{|x_0\rangle,\ |x(t)\rangle \right\},\ 0\leq t\leq 1 
\end{equation*}
with $|x(t)\rangle=\cos\frac{\pi}{2}t|x_1\rangle+\sin\frac{\pi}{2}t|x_2\rangle$, connecting $\cG_0$ with $\cG_1$. 

We introduce an isometry $V': \mathbb{C}^3 \rightarrow \cG^{2,n}_3 $ such that $V'|0\rangle=|x_0\rangle$, $V'|1\rangle=|x_1\rangle$ and $V'|2\rangle=|x_2\rangle$, and 
the corresponding channel is 
   $ \Phi'(\rho)=\mathrm{Tr}_B\left(V'\rho (V')^{\dagger}\right) $
with $\rho$ supported on $\mathbb{C}^3$. 
Let $W_{\cG^{2,n}_2}$ denote the preimage of $\cG^{2,n}_2$ under the isometry $V'$. For any two-dimensional EE subspace $\cG^{2,n}_2$ of $\cG^{2,n}_3$, let $V'|_{W_{\cG^{2,n}_2}}$ denote the corresponding isometry and 
\begin{equation*}
    \begin{split}
        \Phi_{\cG^{2,n}_2}'(\rho)&=\mathrm{Tr}_B\left(V'|_{W_{\cG^{2,n}_2}}\rho \left(V'|_{W_{\cG^{2,n}_2}}\right)^{\dagger}\right)\\
        &=\frac{1}{2}[{I+(\boldsymbol{f}_{\cG^{2,n}_2}'+F_{\cG^{2,n}_2}' \boldsymbol{r})\cdot \boldsymbol{\sigma}}]
    \end{split}
\end{equation*}
with the Bloch vector $\boldsymbol{r}$ of $\rho_{\mathrm{input}}$, where 
\begin{equation}   \label{eq Fij}
\begin{split}
    (F_{\cG^{2,n}_2}')_{i,j}&=\frac{1}{2}\mathrm{Tr}\left[ \Phi_{\cG^{2,n}_2}'\left(\sigma_j\right)\sigma_i \right]\\
    &= \frac{1}{2}\mathrm{Tr}\left[ \mathrm{Tr}_B\left(V'|_{W_{\cG^{2,n}_2}}\sigma_i \left(V'|_{W_{\cG^{2,n}_2}}\right)^{\dagger}\right)\sigma_i \right]
\end{split}
\end{equation}
for $i,j=0,1,2$. To ensure that $\cG^{2,n}_2$ is the EE subspace, we must have $(\boldsymbol{f}_{\cG^{2,n}_2}')^TF_{\cG^{2,n}_2}'=0$ and ${F_{\cG^{2,n}_2}'}^TF_{\cG^{2,n}_2}'=\nu_{\cG^{2,n}_2} I_3$ by the proof of Theorem \ref{la 2cces}, implying that two cases arise, namely $\nu_{\cG^{2,n}_2}=0$ and $\nu_{\cG^{2,n}_2}\neq0$. Furthermore, to ensure that $\cG^{2,n}_2$ is the subspace of the EE subspace $\cG^{2,n}_3$, these nonzero $\nu_{\cG^{2,n}_2}$ must all be equal, and we denote this common value by $u$. 
The parameters $\nu_{\cG^{2,n}_2}$ associated with $\Phi_{\cG^{2,n}_2}'$ are either all equal to $0$ or all equal to $u$. The reasons are as follows. Let $\mathcal{M}$ denote the set consisting of all $V'|_{W_{\cG^{2,n}_2}}$. Define a functional $\overset{\sim}{\mathcal{F}} \colon \mathcal{M} \to \{0,u\} $. By $\mathrm{Tr}((F_{\cG^{2,n}_2}')^TF_{\cG^{2,n}_2}')=\mathrm{Tr}(\nu_{\cG^{2,n}_2} I_3)=3\nu_{\cG^{2,n}_2}$, the explicit mapping of $\mathcal{F}$ can be obtained as 
\begin{equation}   \label{eq nunorm}
\begin{split}
        \nu_{\cG^{2,n}_2}&=\frac{1}{12}\sum_{i,j=0}^2\left[\mathrm{Tr}\left( \mathrm{Tr}_B\left(V'|_{W_{\cG^{2,n}_2}}\sigma_i \left(V'|_{W_{\cG^{2,n}_2}}\right)^{\dagger}\right)\sigma_i \right)\right]^2\\
        &= \frac{1}{12}\left\|F_{\cG^{2,n}_2}'\right\|_{\mathrm{F}}, 
\end{split}
\end{equation}
where $\|\cdot\|_{\mathrm{F}}$ denotes the Frobenius norm of the matrix. The continuity of a partial trace 
together with the continuity of matrix multiplication and the trace 
\cite{Bha97}, implies that the functional $\overset{\sim}{\mathcal{F}}$ is continuous. Let $V'|_{W_{\cG^{2,n}_2}}$ and $\widetilde{V'|_{W_{\cG^{2,n}_2}}}$ be two isometries defined under different orthonormal bases $\{|w_1\rangle,\ |w_2\rangle\}$ and $\{|\overset{\sim}{w_1}\rangle,\ |\overset{\sim}{w_2}\rangle\}$ of the same EE subspace $\cG^{2,n}_2$. Then there exist a unitary matrix $U\in U(2)$ such that $(|\overset{\sim}{w_1}\rangle,\ |\overset{\sim}{w_2}\rangle)=(|w_1\rangle,\ |w_2\rangle)U$, which leads to $\widetilde{V'|_{W_{\cG^{2,n}_2}}}=V'|_{W_{\cG^{2,n}_2}}U$. That is, 
\begin{equation}  \label{eq ranv}
\begin{split}
        &\mathrm{Ran}\left( V'|_{W_{\cG^{2,n}_2}}\right)=\mathrm{Ran}\left(\widetilde{V'|_{W_{\cG^{2,n}_2}}}\right)\\
        &\Rightarrow \widetilde{V'|_{W_{\cG^{2,n}_2}}}=V'|_{W_{\cG^{2,n}_2}}U
\end{split}
\end{equation}
for some unitary matrix $U$, where $\mathrm{Ran}(\cdot)$ denote the range of isometry. An equivalence relation on $\mathcal{M}$ is defined as 
\begin{equation}
    V_1\sim V_2 \iff V_2=V_1U
\end{equation}
for any isometries $V_1, V_2\in \mathcal{M}$. For any given $V'|_{W_{\cG^{2,n}_2}}\in \mathcal{M}$, its equivalence class 
\begin{equation}
    \sim V'|_{W_{\cG^{2,n}_2}}=\left\{V'|_{W_{\cG^{2,n}_2}}U:U \in U(2)\right\}
\end{equation}
uniquely corresponding to a two-dimensional EE subspace $\cG^{2,n}_2$. Let $\mathcal{M}/\sim$ denote the set of equivalence classes in $\mathcal{M}$. Then $\mathcal{M}/\sim$ is equivalent to $G_2(\cG^{2,n}_3)$. We may therefore endow $G_2(\cG^{2,n}_3)$ with a quotient topology 
\begin{equation*}
    \mathcal{T}=\{G_2'\subseteq G_2(\cG^{2,n}_3): \pi^{-1}(G_2') \ \text{is open in}\ \mathcal{M}\}
\end{equation*}
determined by the continuous map $\pi$. Thus, $\left(G_2\left(\cG^{2,n}_3\right), \mathcal{T}\right)$ is a quotient space \cite{Lee13}. Moreover, it is clear that $\pi$ is surjective, so $\pi$ is a quotient map. In addition, for any $V_1,V_2\in \mathcal{M}$, one can obtain that $\pi(V_1)=\pi(V_2)$ implies $\overset{\sim}{\mathcal{F}}(V_1)=\overset{\sim}{\mathcal{F}}(V_2)$. Specifically, Eq. \eqref{eq ranv} can derive that $\pi(V_1)=\pi(V_2)$ implies $V_1=V_2U$. It follows that 
\begin{equation*}
\begin{split}
    \left(F_{\cG^{2,n}_2;V_1}'\right)_{i,j}&=\frac{1}{2}\mathrm{Tr}\left[ \mathrm{Tr}_B\left(V_1\sigma_i V_1^{\dagger}\right)\sigma_i \right]\\
    &=\frac{1}{2}\mathrm{Tr}\left[ \mathrm{Tr}_B\left(V_2\left(\sum_{k=1}^3R_{kj}\sigma_k \right)V_2^{\dagger}\right)\sigma_i \right]\\
    &=\left( F_{\cG^{2,n}_2;V_2}' R(U) \right)_{i,j}
\end{split}
\end{equation*}
with the real orthogonal matrix $R(U)=(R_{kj})_{3\times3}$ determined by $U$. Hence, by Eq. \eqref{eq nunorm}, 
\begin{equation*}
    \overset{\sim}{\mathcal{F}}(V_1)=\frac{1}{12}\left\|F_{\cG^{2,n}_2;V_2}' R(U)\right\|^2_{\mathrm{F}}=\frac{1}{12}\left\|F_{\cG^{2,n}_2;V_2}' \right\|^2_{\mathrm{F}}=\overset{\sim}{\mathcal{F}}(V_2)
\end{equation*}
can be obtained. Define a map $\mathcal{F}: G_2(\cG^{2,n}_3) \to \{0,u\}$. The set $\{0,u\}$ carries the trivial topology $\mathcal{T}'=\{\varnothing, \{0,u\}\}$, so $\left(\{0,u\}, \mathcal{T}'\right)$ is also a topology space. Therefore, by Theorem A.30 in Ref. \cite{Lee13}, we conclude that $\mathcal{F}$ is continuous. The image $\{\nu_t\}$ of a connected space $\cG_t$ under a continuous map $\mathcal{F}$ is connected, which means either $\nu_{\cG^{2,n}_2}=0$ for all $\cG^{2,n}_2$ or $\nu_{\cG^{2,n}_2}=u$ for all $\cG^{2,n}_2$ \cite{Mun00}. 

Suppose that $\nu_{\cG^{2,n}_2}=u$ for all $\cG^{2,n}_2$. Consider the three subspaces $\cG_0$, $\cG_1$ and $\cG'=\mathrm{span}\{|x_1\rangle,\ |x_2\rangle\} \in G_2(\cG^{2,n}_3)$. Then the Bloch representations of reduced density matrices on subsystem $A$ for the states $|x_0\rangle$, $|x_1\rangle$ and $|x_2\rangle$ are, respectively, 
\begin{equation*}
\begin{split}
   &\rho_A^{x_0}=\Phi(\rho_0)=\frac{I+(F_{\mathcal{G}_0} \boldsymbol{r_0})\cdot\boldsymbol{\sigma}}{2},\\ 
   &\rho_A^{x_1}=\Phi(\rho_1)=\frac{I+(F_{\mathcal{G}_1} \boldsymbol{r_1})\cdot\boldsymbol{\sigma}}{2},\\
   &\rho_A^{x_2}=\Phi(\rho_2)=\frac{I+(F_{\mathcal{G}'} \boldsymbol{r_2})\cdot\boldsymbol{\sigma}}{2}, 
\end{split}
\end{equation*}
where $\rho_0=\frac{I+\boldsymbol{r_0}\cdot\boldsymbol{\sigma}}{2},\ \rho_1=\frac{I+\boldsymbol{r_1}\cdot\boldsymbol{\sigma}}{2},\ \rho_2=\frac{I+\boldsymbol{r_2}\cdot\boldsymbol{\sigma}}{2}$ are the Bloch representation of $|x_0'\rangle,\ |x_1'\rangle,\ |x_2'\rangle$ in the two-dimensional state space isomorphic to $\mathbb{C}^2$ corresponding to $|x_0\rangle,\ |x_1\rangle,\ |x_2\rangle$, respectively. Note that for states $|\Phi\rangle,\ |\Psi\rangle\in \cG_2^{2,n}$ and their corresponding states $|\phi\rangle,\ |\psi\rangle$ in the two-dimensional state space isomorphic to $\mathbb{C}^2$, one can obtain $\langle \Psi|\Phi\rangle=\langle \psi |\phi\rangle$ from the fact that $V'|_{W_{\cG^{2,n}_2}}$ is an isometry for any $\cG^{2,n}_2$. 
This implies that the mutual orthogonality of $|x_0\rangle$, $|x_1\rangle$ and $|x_2\rangle$ is equivalent to that of $|x_0’\rangle$, $|x_1’\rangle$ and $|x_2’\rangle$. For $|x_0'\rangle \perp |x_1'\rangle$ and $|\boldsymbol{r_0}|=|\boldsymbol{r_1}|=1$, then 
\begin{equation*}
    \begin{split}
        \left| \langle x_1'|x_2'\rangle \right|^2&=\mathrm{Tr}[|x_1'\rangle \langle x_1'||x_2'\rangle \langle x_2'|]\\
        &=\frac{1}{4}\mathrm{Tr}[(I+\boldsymbol{r_0}\cdot\boldsymbol{\sigma})(I+\boldsymbol{r_1}\cdot\boldsymbol{\sigma})]\\
        &=\frac{1}{2}(1+\boldsymbol{r_{0}}\cdot\boldsymbol{r_{1}})=0, 
    \end{split}
\end{equation*}
which implies $\boldsymbol{r_{0}}\cdot\boldsymbol{r_{1}}=-1$. Thus $\boldsymbol{r_{0}}=-\boldsymbol{r_{1}}$. Similarly, we can deduce that $\boldsymbol{r_{0}}=-\boldsymbol{r_{2}}$ and $\boldsymbol{r_{1}}=-\boldsymbol{r_{2}}$. This yields a contradiction. Therefore, $\nu_{\cG^{2,n}_2}=u$ for all $\cG^{2,n}_2$. Consequently, the reduced density matrices on subsystem $A$ of all states in $\cG_3^{2,n}$ are identical. Thus, under LU equivalence, 
\begin{equation}  \label{eq 3eces}
    \mathcal{G}^{2,n}_{3} \sim_{\mathrm{LU}} \mathrm{span}\{\cos\theta\ket{0,2j}+\sin\theta\ket{1,2j+1}\}_{j=0,1,2}. 
\end{equation}
holds, which implies the $m$-dimensional EE subspaces can exist only when $n\geq 2m$. 

    (2) Consider the $m$-dimensional EE subspaces of $\mathbb{C}^2 \otimes \mathbb{C}^n$ with $m\geq4$. Let $\cV_m=\mathrm{span}\{|\beta_1\rangle,\ |\beta_2\rangle, \cdots,\ |\beta_m\rangle\}$ be its $m$-dimensional EE subspaces, and all states in subspace $\cV_m$ share the same reduced density matrix on subsystem $A$ for $m=4,5,\cdots,[n/2]$. The reason is that, as shown in the proof for case (1), all states belonging to the three-dimensional EE subspaces which constitute $m$-dimensional EE subspaces with $m\geq4$ possess identical reduced density matrices on subsystem $A$. Let $|\beta_i\rangle=|0\rangle|y_i\rangle+|1\rangle|z_i\rangle$. Without loss of generality, we may set the first vector to be in its Schmidt normal form $|\beta_1\rangle=\cos\theta|00\rangle+\sin\theta|11\rangle$ with $\theta\in (0,\frac{\pi}{4}]$, whose reduced density matrix on subsystem $A$ is 
    \begin{equation*}
        \rho_A^{\beta_1}=\begin{pmatrix}
            \cos^2\theta & 0 \\
            0& \sin^2\theta
        \end{pmatrix}. 
    \end{equation*}
    Hence, from 
    \begin{equation*}
        \rho_A^{\beta_i}=\begin{pmatrix}
            \langle y_i|y_i\rangle &  \langle y_i|z_i\rangle \\
             \langle z_i|y_i\rangle&  \langle z_i|z_i\rangle
        \end{pmatrix}=
        \begin{pmatrix}
            \cos^2\theta & 0 \\
            0& \sin^2\theta
        \end{pmatrix}, 
    \end{equation*} 
    it follows that $|\beta_i\rangle=\cos\theta|0\rangle|y'_i\rangle+\sin\theta|1\rangle|z'_i\rangle$ with $\langle y'_i|y'_i\rangle=\langle z'_i|z'_i\rangle=1$ and $\langle y'_i|z'_i\rangle=0$, $i=1,2,\cdots, m$. For any $|\psi\rangle=\sum_{i=1}^{m}k_i|\beta_i\rangle \in \cV_m$ with $\sum_{i=1}^{m}|k_i|^2=1$, we have 
    \begin{equation*}
    \begin{split}
    \mathrm{Tr}_B(|\psi\rangle\langle\psi|)=&(\cos^2\theta|0\rangle\langle0|+\sin^2\theta|1\rangle\langle1|)+\\
    &\sum_{i\neq j}k_ik_j^*\cos\theta\sin\theta(\langle y_i|y_j\rangle|0\rangle\langle0|+\\
    &\langle y_i|z_j\rangle|0\rangle\langle1|+\langle z_i|y_j\rangle|1\rangle\langle0|+\langle z_i|z_j\rangle|1\rangle\langle1| ). 
    \end{split}
    \end{equation*}
    It is required that $\mathrm{Tr}_B(|\psi\rangle\langle\psi|)=\rho_A^{\beta_i}$, from which we obtain $\{|y'_i\rangle,\ |z'_i\rangle, i=1,2,\cdots,m\}$ with $\max{m}=[n/2]$ form an orthonormal basis. Therefore, $\mathcal{V}_m$ is LU equivalent to $\mathcal{G}_{m,1}^{2,n}$ in Eq. \eqref{eq neces}. 

\section{The proof of Lemma \ref{le 33rank2}} 
\label{app:le 33rank2}
For any EE subspace $\cG=\mathrm{span}\{|\psi_1\rangle, |\psi_2\rangle, \cdots, |\psi_l\rangle\}\subseteq\mathbb{C}^3 \otimes \mathbb{C}^3$, with $l\geq2$, we consider the $3 \times 3 $ matrix space $\mathcal{L}=\mathrm{span}\{M_1, M_2, \cdots, M_l\}$  with $M_i$ the coefficient matrix of $|\psi_i\rangle$, $i=1,2,\cdots, l$.  
 
 Consider any matrix $M(s,t)=sM_1+tM_2$ with $s=\frac{1}{\sqrt{1+|x|^2}}, t=\frac{x}{\sqrt{1+|x|^2}}$ and $x \in \mathbb{C}$ in $\mathcal{L}$, whose determinant is 
 \begin{equation}   \label{eq detm33}
     \det(M(s,t))=\prod_{j=1}^3(n_{1j}s+n_{2j}t)
 \end{equation}
 with $n_{1j},n_{2j}\in \mathbb{C}$. Here, $M_1$ and $M_2$ are orthogonal with respect to the Hilbert-Schmidt inner product, i.e., $\mathrm{Tr}(M_1M_2^{\dagger})=0$. This follows from the fundamental theorem of algebra, which allows the bivariate cubic polynomial over $\mathbb{C}$ to be factored into the product form given by Eq. \eqref{eq detm33}. For any factor $n_{1j}s+n_{2j}t$, there exists $(s,t)\neq(0,0)$ satisfying $\det(M(s,t))=0$. Moreover, since $\mathcal{L}$ corresponds to a completely entangled subspace, there must exist a rank-2 matrix in $\mathcal{L}$. 

 Next, we use a proof by contradiction to show that $\mathcal{L}$ contains no rank-3 matrix. In $\mathcal{L}$, the matrix $M_1=[\boldsymbol{m_{11}},\ \boldsymbol{m_{12}},\ \boldsymbol{m_{13}}]$ and $M_2=[\boldsymbol{m_{21}},\ \boldsymbol{m_{22}},\ \boldsymbol{m_{23}}]$, where $\boldsymbol{m_{ij}}$ denotes the $j$-th column of the $i$-th matrix. Suppose that $\mathrm{rank}(M_1)=2$ and $\mathrm{rank}(M_2)=3$. The determinant of $M$ is 
 \begin{equation}   \label{eq detmx33}
     \begin{split}
         \det(M(x))&=\frac{1}{(1+|x|^2)^{\frac{3}{2}}}\det(M_1+xM_2)\\
         &=\frac{1}{(1+|x|^2)^{\frac{3}{2}}}\left[\det(M_1)+a_1x+a_2x^2+a_3x^3 \right], 
     \end{split}
 \end{equation}
 where the coefficients $a_1$, $a_2$ and $a_3$ satisfy $a_1=\det[\boldsymbol{m_{21}},\ \boldsymbol{m_{12}},\ \boldsymbol{m_{13}}]+\det[\boldsymbol{m_{11}},\ \boldsymbol{m_{22}},\ \boldsymbol{m_{13}}]+\det[\boldsymbol{m_{11}},\ \boldsymbol{m_{12}},\ \boldsymbol{m_{23}}]$, $a_2=\det[\boldsymbol{m_{21}},\ \boldsymbol{m_{22}},\ \boldsymbol{m_{13}}]+\det[\boldsymbol{m_{21}},\ \boldsymbol{m_{12}},\ \boldsymbol{m_{23}}]+\det[\boldsymbol{m_{11}},\ \boldsymbol{m_{22}},\ \boldsymbol{m_{23}}]$ and $a_3=\det(M_2)$. From $\mathrm{rank}(M_1)=2$ and $\mathrm{rank}(M_2)=3$, we deduce $\det(M_1)=0$ and $\det(M_2)\neq 0$. Eq. \eqref{eq detmx33} can then be written as 
 \begin{equation}  \label{eq detmx331}
     \det(M(x))=\frac{1}{(1+|x|^2)^{\frac{3}{2}}}x^kp(x), 
 \end{equation}
 where $p(x)$ is a polynomial in $x$ and $k\in \{1,2,3\} $. Let the eigenvalues of the reduced density matrix of the state $|\psi(x)\rangle=\frac{1}{\sqrt{1+|x|^2}}(|\psi_1\rangle+x|\psi_2\rangle)$ corresponding to $M(x)$ on subsystem $A$ be $\lambda_1(x)$, $\lambda_2(x)$ and $\lambda_3(x)$ in descending order. Then, 
 \begin{equation}   \label{eq detlambda}
     \det(\rho_A^{\psi(x)})=\lambda_1(x)\lambda_2(x)\lambda_3(x). 
 \end{equation} 
 Additionally, we have 
 \begin{equation}   \label{eq detmx332}
 \begin{split}
    \det\left(\rho_A^{\psi(x)}\right)&=\det\left[M(x)M(x)^{\dagger}\right]
     =|\det M(x)|^2
 \end{split}
 \end{equation}
 with * denotes the complex conjugate. Combining Eqs. \eqref{eq detmx331}, \eqref{eq detlambda} and \eqref{eq detmx332} yields 
 \begin{equation}
     \lambda_3(x) = |x|^{2k} q(x) 
 \end{equation}
 with $q(x)= \frac{1}{(1+|x|^2)^3\lambda_1(x)\lambda_2(x)}|p(x)|^2$. Let $\Lambda(x)=-\lambda_1(x)\log_2 \lambda_1(x)-\lambda_2(x)\log_2 \lambda_2(x)$. Then the difference between the entanglement measures of the states $|\psi(x)\rangle$ and $|\psi(0)\rangle$ is 
 \begin{equation}   \label{eq diffx0}
 \begin{array}{rcl}
    &&E(|\psi(x)\rangle)-E(|\psi(0)\rangle)\\&&=-|x|^{2k} q(x)\log_2\left(|x|^{2k} q(x)\right)+
     \Lambda(x)-\Lambda(0). 
\end{array}
 \end{equation}
 Since it suffices to consider the behavior along the real axis, we restrict $x$ to $\mathbb{R}$. Then $q(x)$, viewed as a function of the real variable $x$, is a real analytic function on $0<x<\epsilon$ and $q(0)>0$ ensured by $\det(M_2)\neq0$, it follows that 
 \begin{equation}   \label{eq qx}
     q(x)=q(0)+O(x), 
 \end{equation}
 where $\epsilon$ is an infinitesimal quantity and $O(x)$ is an infinitesimal of the same order as $x$. In addition, $\Lambda(x)-\Lambda(0)$ is also a real analytic near $x=0$ if only real values of $x$ are considered. Hence, 
 \begin{equation}    \label{eq lamx0}
     \Lambda(x)-\Lambda(0)=\sum_{i=m}^na_ix^i+O(x^{n+1})
 \end{equation}
 where
    $ m=\min\{i\geq0:a_i\neq0\}$
 is the order of the first non-vanishing term in the Taylor expansion. Substituting Eqs. \eqref{eq qx} and \eqref{eq lamx0} into Eq. \eqref{eq diffx0} yields 
 \begin{equation}
\begin{split}
         &E(|\psi(x)\rangle)-E(|\psi(0)\rangle)=\\
         &\sum_{i=m}^na_ix^i-2kx^{2k}q(0)\log_2x +O\left(x^{\min\{n+1,2k\}}\right). 
\end{split}
 \end{equation} 
To derive a contradiction, we discuss the following three cases and show that in each case $E(|\psi(x)\rangle)\neq E(|\psi(0)\rangle)$. 

 (1) When $m<2k$, 
 \begin{equation*}
 \begin{split}
          &\lim_{x\rightarrow0^+}\frac{E(|\psi(x)\rangle)-E(|\psi(0)\rangle)}{x^m}=a_m+\sum_{i>m}a_ix^{i-m}-\\
          &2kx^{2k-m}q(0)\log_2x +O\left(x^{\min\{n+1,2k\}-m}\right)=a_m\neq0. 
 \end{split}
 \end{equation*}

 (2) When $m=2k$, 
 \begin{equation*}
 \begin{split}
          \lim_{x\rightarrow0^+}\frac{E(|\psi(x)\rangle)-E(|\psi(0)\rangle)}{x^{2k}}=a_{2k}-2kq(0)\log_2x +O\left(1\right)
 \end{split}
 \end{equation*}
tends to infinity. 

 (3) When $m>2k$, 
 \begin{equation*}
 \begin{split}
          \lim_{x\rightarrow0^+}\frac{E(|\psi(x)\rangle)-E(|\psi(0)\rangle)}{x^{2k}}=-2kq(0)\log_2x +O\left(1\right)
 \end{split}
 \end{equation*}
 tends to infinity. 
 
 The results for cases (1), (2) and (3) all imply that there exist $x\in (0,\epsilon)$ such that $E(|\psi(x)\rangle)-E(|\psi(0)\rangle)\neq0$. 

\section{The proof of Lemma \ref{th 33eces23}} 
\label{app:th 33eces23}

(i) Let $\mathcal{G}=\mathrm{span}\{|\eta_1\rangle,\ |\eta_2\rangle\}$ be a two-dimensional EE subspace of two-qutrit system. Without loss of generality, we can set $|\eta_1\rangle=\cos\theta|00\rangle+\sin\theta|11\rangle$ with $\theta\in(0,\frac{\pi}{4}]$. Let the coefficient matrices corresponding to $|\eta_1\rangle$ and $|\eta_2\rangle$ be $A$ and $B$, respectively. Then the coefficient matrix corresponding to any state in $\mathcal{G}$ is $M(z,w)=zA+wB$ with $z,w\in\mathbb{C}$ and $(z,w)\neq(0,0)$. Recall that two $m\times n $ matrices $M_1(z,w)$ and $M_2(z,w)$ are said to be strictly equivalent if there exist two constant nonsingular matrices $U\in \mathbb{C}^{m\times m}$ and $V\in \mathbb{C}^{n\times n}$ such that $UM_1(z,w)V=M_2(z,w)$ \cite{DeT17}. The Lemma \ref{le 33rank2} tells us that $M(z,w)=zA+wB$ with $z,w\in\mathbb{C}$ and $(z,w)\neq(0,0)$ are all of rank 2. Thus, $M(z,w)=zA+wB$ with $(z,w)\neq(0,0)$ is strictly equivalent to a Kronecker canonical form (KCF) $\mathcal{K}(M)$ containing only one $\epsilon$-order right singular block
\begin{equation*}
L_\varepsilon =
\begin{pmatrix}
\lambda & 1 & & \\
& \lambda & 1 & \\
& & \ddots & \ddots \\
& & & \lambda & 1
\end{pmatrix}_{\varepsilon\times(\varepsilon+1)},
\end{equation*}
and one $\eta$-order left singular block $L_{\eta}^{\mathrm{T}}$, where $L_{\eta} $ is right singular block \cite{FRG59}. Therefore, there are three possible forms for the KCF of $M(z,w)=zA+wB$ with $(z,w)\neq(0,0)$, namely, \begin{equation}   \label{eq KCFs}
  \mathcal{K}_0=L_0 \oplus L_2^{\mathrm{T}}, \quad \mathcal{K}_1=L_1 \oplus L_1^{\mathrm{T}}, \quad
  \mathcal{K}_2=L_2 \oplus L_0^{\mathrm{T}}. 
\end{equation}
The right (left) singular blocks in $\mathcal{K}(M)$ correspond to vectors in the right (left) rational nullspace of $M(z,w)$, which is defined by $\mathcal{N}_r(M) = \bigl\{ x(z,w) \in \mathbb{C}(z,w)^{n\times 1} : M(z,w) x(z,w) \equiv 0 \bigr\}$ ($\mathcal{N}_\ell(M) = \big\{  y(z,w)^{\mathrm{T}} \in \mathbb{C}(z,w)^{1\times m} : 
        y(z,w)^{\mathrm{T}} M(z,w) \equiv 0^{\mathrm{T}} \big\}$). 
More precisely, let $\varepsilon_1 \le \cdots \le \varepsilon_p$ and $\eta_1 \le \cdots \le \eta_q$ be the orders of the right and left singular blocks in $\mathcal{K}(M)$, respectively. Then $\mathcal{N}_r(M)$ and $\mathcal{N}_\ell(M)$ admit bases $\{x_1(z,w),\dots,x_p(z,w)\}$ and $\{y_1(z,w)^{\mathrm{T}},\dots,y_q(z,w)^{\mathrm{T}}\}$ consisting of vector polynomials with $\deg x_i = \varepsilon_i$ and $\deg y_j = \eta_j$ \cite{FRG59}. 
To ensure that the states in $\mathcal{G}$ are LU equivalent, particular attention must be paid to whether the constant nonsingular matrix can be chosen to be unitary, when using the bullspace to simplify $M(z,w)$ in what follows. 

(1) For the matrix $M(z,w)$ with KCF $\mathcal{K}_0$, there exists a nonzero constant vector $\boldsymbol{\xi_1}$ such that $M(z,w)\boldsymbol{\xi_1}=\boldsymbol{0}$. There must exist a unitary matrix $U_0$ such that $\boldsymbol{\xi_1}=U_0\boldsymbol{e_1}$ with $\boldsymbol{e_1}=(1,0,0)^{\mathrm{T}}$. Then, we have $ M(z,w)U_0\boldsymbol{e_1}=\boldsymbol{0}$, which implies that 
\begin{equation}  \label{eq MU1}
    M(z,w)U_0=\begin{pmatrix}
        0&a_{12}(z,w)&a_{13}(z,w)\\
        0&a_{22}(z,w)&a_{23}(z,w)\\
        0&a_{32}(z,w)&a_{33}(z,w)
    \end{pmatrix}, 
\end{equation}
where $a_{ij}(z,w)$ is a homogeneous polynomial of degree one in $z$ and $w$. 
This means that the two-dimensional EE subspace of two-qutrit in this strict equivalence class is exactly that of $\mathbb{C}^3\otimes\ \mathbb{C}^2$. Therefore, Eq. \eqref{eq th84} gives that Eq. \eqref{eq 33eces21} is an EE subspace of two-qutrit space. 

(2) For the matrix $M(z,w)$ with KCF $\mathcal{K}_1$, the vector polynomials in both its right and left rational nullspaces are all of degree one \cite{DeT17}. Let $\boldsymbol{x}(z,w)=z\boldsymbol{x_0}+w\boldsymbol{x_1}$ be a vector polynomial in the right rational nullspace of $M(z,w)$, where $\boldsymbol{x_0}$ and $\boldsymbol{x_1}$ are constant vectors. This means that for all $z,w\in\mathbb{C}$, 
\begin{equation}  \label{eq ker} 
M(z,w)\boldsymbol{x}(z,w)=z^2A\boldsymbol{x_0}+zwA\boldsymbol{x_1}+zwB\boldsymbol{x_0}+w^2B\boldsymbol{x_1}\equiv\boldsymbol{0}
\end{equation} 
holds. Hence, 
\begin{equation}  \label{eq ker1} 
A\boldsymbol{x_0}=B\boldsymbol{x_1}=\boldsymbol{0}
\end{equation} and 
\begin{equation}  \label{eq ker2}  
A\boldsymbol{x_1}+B\boldsymbol{x_0}=\boldsymbol{0}. 
\end{equation} 
The vectors $\boldsymbol{x_0}$ and $\boldsymbol{x_1}$ are independent; otherwise, 
\begin{equation*}   
M(z,w)(z\boldsymbol{x_0}+\lambda w\boldsymbol{x_0})=(z+\lambda w)M(z,w)\boldsymbol{x_0}=\boldsymbol{0}
\end{equation*} 
for any $z,w\in\mathbb{C}$ would force a constant vector in the right rational kernel, which is a contradiction. Hence, a two-dimensional subspace $S=\mathrm{span}\{\boldsymbol{x_0}, \boldsymbol{x_1}\}$ can be defined. Let $\boldsymbol{y_2}=\frac{B\boldsymbol{x_0}}{|B\boldsymbol{x_0}|}\in \mathbb{C}^3$ with Euclidean norm $|\cdot|$. 
Eqs. \eqref{eq ker1} and \eqref{eq ker2} yield $M(z,w)\boldsymbol{x_0}=wB\boldsymbol{x_0}\in \mathrm{span}\{\boldsymbol{y_2}\}$, $M(z,w)\boldsymbol{x_1}=-zB\boldsymbol{x_0}\in \mathrm{span}\{\boldsymbol{y_2}\}$. For any $\boldsymbol{x'}=s\boldsymbol{x_0}+t\boldsymbol{x_1}\in S$, we have $M(z,w)\boldsymbol{x'}
=(sw-tz)B\boldsymbol{x_0}\in \mathrm{span}\{\boldsymbol{y_2}\}$. We then choose an orthonormal basis of $S$, add a vector orthogonal to both of them, and normalize the extended set, denoting it by $\{\boldsymbol{u_0},\boldsymbol{u_1},\boldsymbol{u_2}\}$. Similarly, $M(z,w)\boldsymbol{u_0}, M(z,w)\boldsymbol{u_1} \in \mathrm{span}\{\boldsymbol{y_2}\}$ also holds. Let $U_1=(\boldsymbol{u_0},\boldsymbol{u_1}, \boldsymbol{u_2})$ be a $3\times3$ unitary matrix. There must exist a $3\times 3$ unitary matrix $U_1'$ such that $U_1'\boldsymbol{y_2}=\boldsymbol{e_3}$ with $\boldsymbol{e_3}=(0,0,1)^{\mathrm{T}}$. Hence, $U_1'M(z,w)\boldsymbol{u_0},\ U_1'M(z,w)\boldsymbol{u_1} \in \mathrm{span}\{\boldsymbol{e_3}\}$, which implies 
\begin{equation}  \label{wq U1'MU}
U_1'M(z,w)U_1=\begin{pmatrix} 
0&0&b_{13}(z,w)\\
0&0&b_{23}(z,w)\\
b_{31}(z,w)&b_{32}(z,w)&b_{33}(z,w)
\end{pmatrix}, 
\end{equation}
where $b_{ij}(z,w)$ is a homogeneous polynomial of degree one in $z$ and $w$. Let $U_1'M(z,w)U_1$ be denoted by $M_1(z,w)$, which will be the focus of our discussion below. 


From Lemma \ref{le 33rank2}, all states in $\cG$ have the same Schmidt vector $(\sqrt{\lambda}, \sqrt{1-\lambda},0)$ with $\lambda\in(0,1/2]$, which implies that $\cG \subseteq \mathbb{C}^3 \otimes \mathbb{C}^3$ is an EE subspace if and only if the reduced density matrix $\rho_A$ of any state in this space have the same characteristic polynomial 
   $P(\lambda)=\lambda^3-\lambda^2+\frac{1}{2}\left[1-\mathrm{Tr}\rho_A^2\right]\lambda$, 
which implies $\mathrm{Tr}\rho_A^2$ is a constant. Using this equivalence condition 
, we obtain 
\begin{equation}   \label{eq (2)equicond}
\begin{split}
    &\left(|b_{13}(z,w)|^2+|b_{23}(z,w)|^2\right)\left(|b_{31}(z,w)|^2+|b_{32}(z,w)|^2\right)\\
    &=\cos^2\theta\sin^2\theta(|z|^2+|w|^2)^2, 
\end{split}
\end{equation}
for any $z,w\in\mathbb{C}$. 

Let $b_{13}(z,w)=\delta_1 w+\delta_2 z$, $b_{23}(z,w)=\delta_3 w+\delta_4 z$ and $C=\begin{pmatrix}
    \delta_1&\delta_2\\
    \delta_3&\delta_4
\end{pmatrix}$. Then, 
\begin{equation}  \label{eq sumnorm}
    |b_{13}(z,w)|^2+|b_{23}(z,w)|^2=(z^*, w^*)C^{\dagger}C(z,w)^{\mathrm{T}}. 
\end{equation}
Here, $C^{\dagger}C>\boldsymbol{0}$ because, for $(z,w)\ne(0,0)$, the quadratic form in Eq. \eqref{eq sumnorm} is strictly positive by $\mathrm{rank}(M(z,w))=2$. 
Thus, there exists a unitary matrix $U=(u_{ij}),\ i,j=1,2$ such that $U^{\dagger}C^{\dagger}CU=\mathrm{diag}\{p_1,p_2\}$ with $p_1,p_2>0$. At this point, 
\begin{equation}  \label{eq X}
    |b_{13}(z,w)|^2+|b_{23}(z,w)|^2=(z^*, w^*)U\mathrm{diag}\{p_1,p_2\}U^{\dagger}(z,w)^T. 
\end{equation}
Taking $z=z^*u_{11}+w^*u_{21}$ and $w=z^*u_{12}+w^*u_{22}$, Eq. \eqref{eq X} simplifies to 
\begin{equation}   \label{eq X1}
    |b_{13}(z,w)|^2+|b_{23}(z,w)|^2=p_1|z|^2+p_2|w|^2, 
\end{equation}
and the original structure of $M(z,w)$ remains unchanged. Let 
\begin{equation}   \label{eq Y}
    |b_{31}(z,w)|^2+|b_{32}(z,w)|^2=q_1|z|^2+q_2|w|^2+q_3zw^*+q_3^*z^*w. 
\end{equation}
Substituting Eqs. \eqref{eq Y} and \eqref{eq X1} into Eq. \eqref{eq (2)equicond} and using the arbitrariness of $z$ and $w$, the expression simplifies to 
\begin{equation}
    (p_1|z|^2+p_2|w|^2)(q_1|z|^2+q_2|w|^2)=\cos^2\theta\sin^2\theta(|z|^2+|w|^2)^2.
\end{equation}
By comparing the coefficients of $|z|^4$, $|w|^4$ and $|z|^2|w|^2$, we obtain 
$p_1=p_2:=p$, $q_1=q_2:=q$ and $p_1q_1=\cos^2\theta\sin^2\theta$. 
Then 
\begin{equation}  \label{eq treq}
\begin{split}
        \mathrm{Tr}(MM^{\dagger})&=p(|z|^2+|w|^2)+q(|z|^2+|w|^2)+|b_{33}(z,w)|^2\\
        &=|z|^2+|w|^2, 
\end{split}
\end{equation}
which implies $|b_{33}(z,w)|^2=(1-p-q)(|z|^2+|w|^2)$. There exists $(z_0,w_0)\ne(0,0)$ such that $|b_{33}(z_0,w_0)|^2=0$, hence $p+q=1$, i.e., $|b_{33}(z_0,w_0)|^2=0$. Now, Eq. \eqref{eq treq} reduces to $p+q=1$. Hence, $\{p,q\}=\{\cos^2\theta,\sin^2\theta\}$ can be derived. 
Therefore, we obtain 
\begin{equation*}
    M(z,w) \sim_{\mathrm{LU}} \begin{pmatrix}
        0&0&\cos\theta z\\
        0&0&\cos\theta w\\
        \sin\theta z&\sin\theta w&0
    \end{pmatrix}. 
\end{equation*}
Finally, Eq. \eqref{eq 33eces22} follows. 

(3) For the matrix $M(z,w)$ with KCF $\mathcal{K}_2$, there exists a nonzero constant vector $\boldsymbol{\xi_2}$ such that $\boldsymbol{\xi_2}^{\mathrm{T}}M(z,w)=\boldsymbol{0}^{\mathrm{T}}$. There must exist a unitary matrix $U_2$ such that $\boldsymbol{\xi_2}=U_2\boldsymbol{e_3}$. Then, we have $\boldsymbol{e_3}^{\mathrm{T}} U_2^{\mathrm{T}}M(z,w)=\boldsymbol{0}^{\mathrm{T}}$, which implies that 
\begin{equation}   \label{eq U2M}
    U_2^{\mathrm{T}}M(z,w)=\begin{pmatrix}
        d_{11}(w,z)&d_{12}(w,z)&d_{13}(w,z)\\
        d_{21}(w,z)&d_{22}(w,z)&d_{23}(w,z)\\
        0&0&0
    \end{pmatrix}, 
\end{equation}
where $d_{ij}(z,w)$ is a homogeneous polynomial of degree one in $z$ and $w$. 
This means that the two-dimensional entangled EE subspace of two-qutrit is exactly that of $\mathbb{C}^2\otimes\ \mathbb{C}^3$.

(ii) Add an orthonormal basis vector $|\eta_3\rangle$ to the two-dimensional EE subspace $\mathcal{G}$ in Case (i), making it a three-dimensional EE subspace $\mathcal{Q}$ of two-qutrit system. Let the coefficient matrix corresponding to $|\eta_3\rangle$ be $C=(c_{ij}),\ i,j=0,1,2$. Then, for $x,y,z\in \mathbb{C}$ with $(x,y,z)\neq(0,0,0)$, the matrix $N(x,y,z)=xA+yB+zC,$ is the coefficient matrix corresponding to any state in $\mathcal{Q}$. Based on the results in Case (i), we proceed to derive $|\eta_3\rangle$. 

(1) Let $A$ and $B$ be the coefficient matrices corresponding to the two basis vectors $\sqrt{\frac{2}{3}}|00\rangle+\sqrt{\frac{1}{3}}|11\rangle$ and $\sqrt{\frac{1}{3}}|10\rangle+\sqrt{\frac{2}{3}}|21\rangle$ in Eq. \eqref{eq 33eces21}, respectively. Since $N(x,y,z)$ is a rank-$2$ matrix, for any $x,y,z\in\mathbb{C}$ and $(x,y,z)\neq(0,0,0)$, we have $\det(xA+yB+zC)=0$, 
which can derive $c_{02}=c_{12}=c_{22}=0$. This means that any three-dimensional entangled EE subspace of two-qutrit system can be regarded as a three-dimensional EE subspace of $\mathbb{C}^3\otimes\mathbb{C}^2 $. This is impossible by (1) in Theorem \ref{le necns}. 

(2) Let $A$ and $B$ be the coefficient matrices corresponding to the two basis vectors $\cos\theta|02\rangle+\sin\theta|20\rangle$ and $\cos\theta|12\rangle+\sin\theta|21\rangle$ in Eq. \eqref{eq 33eces22}, respectively. Since $N(x,y,z)$ is a rank-$2$ matrix, for any $x,y,z\in\mathbb{C}$ and $(x,y,z)\neq(0,0,0)$, we have $\det(xA+yB+zC)=0$, 
which can derive 
\begin{equation*}
    c_{00} = 0,\quad c_{11}=0,\quad c_{10}=-c_{01} ,
\end{equation*}
\begin{equation*}
    c_{01}\left(\cos\theta c_{20} - \sin\theta c_{02}\right)=0 
\end{equation*}
and 
\begin{equation*}
    c_{01}\left(\sin\theta c_{12}- \cos\theta c_{21}\right)=0. 
\end{equation*}

(a) When $c_{01}\neq0$, we have $\cos\theta c_{20}-\sin\theta c_{02}=0$ and $\sin\theta c_{12}-\cos\theta c_{21}=0$. 
Using the orthogonality of the basis vectors, we obtain $c_{02}=c_{20}
=0$ and $c_{12}=c_{21}
=0$. At this point, 
\begin{equation*}
    C=\begin{pmatrix}
        0&c_{01}&0\\
        -c_{01}&0&0\\
        0&0&c_{22}\\
    \end{pmatrix}
\end{equation*} 
Since $\mathrm{rank}(C)=2$, it follows that $c_{22}=0$. The normalization condition then gives $|c_{01}|^2=\frac{1}{2}$, i.e., $c_{10}=-c_{01}=\frac{1}{\sqrt{2}}$. From the equal-entanglement condition, we obtain $|\cos\theta|^2=|\sin\theta|^2=\frac{1}{2}$. Therefore, the three-dimensional EE subspace extended from the space $\mathcal{G}^{3,3}_{2}(\theta)$ in Eq. \eqref{eq 33eces22} is precisely the one given in Eq. \eqref{eq 33eces3}. 

(b) When $c_{01}=c_{10}=0$, the orthogonality of the basis vectors yields $c_{02}=-\frac{\sin\theta}{\cos\theta}c_{20}$ and $c_{12}=-\frac{\sin\theta}{\cos\theta}c_{21}$. At this point, we have 
\begin{equation*}
    C=\begin{pmatrix}
        0&0&c_{02}\\
        0&0&c_{12}\\
        -\frac{\cos\theta}{\sin\theta}c_{02}&-\frac{\cos\theta}{\sin\theta}c_{12}&c_{22}\\
    \end{pmatrix}
\end{equation*} 
and 
\begin{equation*}
    N(x,y,z)=\begin{pmatrix}
        0&0&n_{13}(x,z)\\
        0&0&n_{23}(y,z)\\
        n_{31}(x,z)&n_{32}(y,z)&n_{33}(z)\\
    \end{pmatrix} 
\end{equation*}
with $n_{13}(x,z)=\cos\theta x+c_{02}z$, $n_{23}(y,z)=\cos\theta y+c_{12}z$, $n_{31}(x,z)=\sin\theta x-\frac{\cos\theta}{\sin\theta}c_{02}z$, $n_{32}(y,z)=\sin\theta y-\frac{\cos\theta}{\sin\theta}c_{12}z$ and $n_{33}(z)=c_{22}z$, which has the same form as matrix $M_1(z,w)$ in Case (i) (2). Replacing $b_{13}(z,w)$ with $n_{13}(x,z)$, $b_{23}(y,z)$ with $n_{23}(z,w)$, $b_{31}(x,z)$ with $n_{31}(z,w)$, $b_{32}(z,w)$ with $n_{32}(y,z)$, and $b_{33}(z)$ with $n_{33}(z,w)$ in Eq. \eqref{eq (2)equicond}, and comparing the coefficients, we again obtain $|\cos\theta|^2=|\sin\theta|^2=\frac{1}{2}$, which means the three-dimensional EE subspace $\mathcal{G}^{3,3}_{3}$ in Eq. \eqref{eq 33eces3}. 

(3) Let $A$ and $B$ be the coefficient matrices corresponding to the two basis vectors $\sqrt{\frac{2}{3}}|00\rangle+\sqrt{\frac{1}{3}}|11\rangle$ and $\sqrt{\frac{1}{3}}|01\rangle+\sqrt{\frac{2}{3}}|12\rangle$ in Eq. \eqref{eq th84}, respectively. Analogously to Case (ii) (1), for any $x,y,z\in\mathbb{C}$ and $(x,y,z)\neq(0,0,0)$, we have $\det(xA+yB+zC)=0$, 
which can derive $c_{20}=c_{21}=c_{22}=0$. At this point, two-qutrit space is reduce to $\mathbb{C}^2\otimes\mathbb{C}^3 $, 
and the space $\mathcal{G}^{2,3}_{2}$ in Eq. \eqref{eq th84} still does not admit a three-dimensional equal-entanglement extension.

\section{The proof of unitary covariance of channel $\Phi_3$ in TABLE \ref{tab:EE_channel} }
\label{app:ucPhi4}
For the channel $\Phi_4$ in TABLE \ref{tab:EE_channel}, one can obtain 
\begin{equation}    \label{eq phi4}
\begin{split}
    &\Phi_4(U\rho U^{\dagger})=\\
    &\frac{1}{3}\left[\operatorname{Tr}(\rho)I_3+\sum_{i=1}^{3}\operatorname{Tr}(\rho\sigma_i)\left(\sum_{j=1}^3R_{ji}J_j\right)\right]
\end{split}
\end{equation}
from $U\sigma_iU^{\dagger}=\sum_{j=1}^3R_{ji}\sigma_j$ with a real three-dimensional orthogonal matrix $R=(R_{ji})\in O(3)$, for any unitary matrix $U\in U(2)$. Let $SU(n)$ and $SO(n)$ denote the special unitary group of degree $n$ and the special orthogonal group of degree $n$, respectively. For any unitary matrix, there is a special unitary matrix that differs from it only by a global phase. This global phase is eliminated in the unitary transformation, so it suffices to consider $U\in SU(2)$. At this point, $R\in SO(3)$ \cite{hall15}. Consider the Lie algebra $\mathfrak{so}(3)$ of the matrix Lie group $SO(3)$, as well as the subspace $\mathfrak{gl}(V)=\mathrm{span}\{J_1,J_2,J_3\}$ of the Lie algebra $\mathfrak{gl}(\mathbb{C}^3)$ of complex linear operators acting on $\mathbb{C}^3$ with $J_i,\ i=1,2,3$ shown in Eq. \eqref{eq J123}, and define a map $\pi: \mathfrak{so}(3) \to \mathfrak{gl}(V)$ such that $\pi(F_i)=-\mathrm{i}J_i$, where 
\begin{equation*}
    F_1= \begin{pmatrix} 
0 & 0 & 0 \\ 
0 & 0 & -1 \\ 
0 & 1 & 0 
\end{pmatrix},\ 
F_2 = \begin{pmatrix} 
0 & 0 & 1 \\ 
0 & 0 & 0 \\ 
-1 & 0 & 0 
\end{pmatrix},\ 
F_3 = \begin{pmatrix} 
0 & -1 & 0 \\ 
1 & 0 & 0 \\ 
0 & 0 & 0 
\end{pmatrix}
\end{equation*}
form a basis for the Lie algebra $\mathfrak{so}(3)$. Extend the map $\pi(F_i)=-\mathrm{i}J_i$ to $\mathfrak{so}(3)$. More precisely, for any $X=\sum_{i=1}^3x_iF_i \in \mathfrak{so}(3)$, we define $\pi(X)=\sum_{i=1}^3x_i\pi(F_i)$, which is evidently a linear map. In addition, one can derive $\pi([F_j,F_k])=[\pi(F_j),\pi(F_k)]$ with $[F_j,F_k]=F_jF_k-F_kF_j$, which makes $\mathfrak{gl}(V)$ a subalgebra of $\mathfrak{gl}(\mathbb{C}^3)$. Thus, $\pi$ is a Lie algebra homomorphism and hence a representation of $\mathfrak{so}(3)$ \cite{hall15}. Additionally, a corresponding representation $\Pi$ of $SO(3)$ exist \cite{hall15}. Furthermore, for $\pi(F_i)$ and $J_i$, we have $[\pi(F_j), J_k] = \sum_{l=1}^{3} \varepsilon_{jkl} J_l$ with the Levi-Civita symbol $\epsilon_{ijk}$ for $j,k,l\in \{1,2,3\}$. This means that $\boldsymbol{J}=\Pi(R)(=(J_1,J_2,J_3)$ is a vector operator, i.e., 
\begin{equation}   \label{eq VO}
    (R\boldsymbol{v})\cdot \boldsymbol{J}=\Pi(R)(\boldsymbol{v}\cdot\boldsymbol{J})\Pi(R)^{-1}
\end{equation}
for any vector $\boldsymbol{v}\in \mathbb{R}^3$ \cite{hall15}. Since $\pi(X)$ is skew self-adjoint for all $X\in \mathfrak{so}(3)$ and $SO(3)$ is connected, $\Pi(R)$ is a unitary operator \cite{hall15}. If we choose $\boldsymbol{v}$ in Eq. \eqref{eq VO} to be $\boldsymbol{e_i}=|i\rangle,\ i=0,1,2$, it follows that 
\begin{equation}  \label{eq CV1}
    \sum_{j=1}^3R_{ji}J_j=\Pi(R)(J_i)\Pi(R)^{-1}. 
\end{equation}
Therefore, substituting Eq. \eqref{eq CV1} into Eq. \eqref{eq phi4} shows that the channel $\Phi_4$ is unitarily covariant. 


\bibliography{apssamp}

\end{document}